\documentclass[submit]{smj}

\usepackage{float}
\usepackage{booktabs}

\usepackage{caption}
\usepackage{tabularx}
\usepackage{array}
\usepackage{amsmath}
\usepackage{adjustbox}
\usepackage{multirow}

\Author{Irina Kondaurova\Affil{1}\ORCID{0009-0003-6895-1830}, 
        Jeremy T.\ Gaskins\Affil{2}, 
        Gregory Barnes\Affil{3},
        and Dan O. Popa \Affil{4,5}
}
\AuthorRunning{Irina Kondaurova \textrm{et al.}}

\Affiliations{

\item Department of Medicine, School of Medicine,
Christina Lee Brown Envirome Institute,
University of Louisville, Louisville, KY, USA

\item Department of Bioinformatics and Biostatistics,
School of Public Health and Information Sciences,
University of Louisville, Louisville, KY, USA

\item Department of Neurology, School of Medicine,
University of Louisville, Louisville, KY, USA

\item Louisville Automation and Robotics Research
Institute (LARRI), University of Louisville,
Louisville, KY, USA

\item Department of Electrical and Computer Engineering,
Speed School of Engineering,
University of Louisville, Louisville, KY, USA

}

\CorrAddress{Irina Kondaurova, 
         Department of Medicine, 
   School of Medicine, Christina Lee Brown Envirome Institute, University of Louisville, Louisville, KY, USA}
\CorrEmail{irina.kondaurova@louisville.edu}
\CorrPhone{(+1)\;502\;930\;6410}

\Title{Classification through a Bayesian Latent Score Model for Multivariate Functional Data with Application to Autism Spectrum Disorder Scoring }
\TitleRunning{Latent Score Classification for Multivariate Functional Data}

\Abstract{
Automated classification of autism spectrum disorder (ASD) from facial-expression trajectories is a  challenging task due to complex temporal dependence structures and limited sample sizes in biomedical studies. We propose a hierarchical Bayesian functional modeling framework for classification of multivariate functional data arising from human–robot interaction (HRI) experiments. The model represents facial action unit (AU) intensity trajectories through a low-dimensional latent structure that separates population-level functional patterns from subject-specific latent traits while accounting for AU- and emotion-specific dependence.

To address computational challenges, parameter estimation is performed using a Variational Bayes algorithm. Classification is conducted through an embedded logistic regression layer defined on the latent trait space, producing interpretable subject-level ASD probability estimates. These estimates can be further used for classification or ASD risk stratification. Soft orthonormalization priors are incorporated to improve identifiability and numerical stability of the latent loading functions.

Simulation studies demonstrate that the proposed framework consistently outperforms a standard logistic regression classifier that uses functional principal component scores across multiple signal strengths and latent dimensions. It is also robust to misspecification to the latent dimension. Application to an HRI dataset further demonstrates that our latent representations capture complex facial-expression variability associated with ASD. Overall, the proposed framework provides a flexible and interpretable Bayesian approach for classification of multivariate functional biomedical data.
 
}


\begin{document}

\maketitle

\section{Introduction}\label{Introduction}

Functional data arising from time-evolving biological and behavioral processes are increasingly common in biomedical and engineering applications \citep{wang2016functional,ruffieux2023patient,orozco2025functional}. In many modern settings, such data are observed as collections of curves with complex dependence structures, including repeated measurements within subjects, correlations across multiple signals, and hierarchical organization across experimental conditions \citep{ zhu2012robust,greven2017general,zhou2025prediction}. Traditional functional data analysis (FDA) methods have largely focused on independent curves and are often not well suited for handling multilevel dependence and cross-function correlations inherent in such data \citep{wang2016functional,cao2018simultaneous,wang2024review}.

In recent years, Bayesian approaches to functional data analysis have gained substantial attention due to their flexibility in modeling complex dependence structures and their ability to provide principled uncertainty quantification \citep{berrendero2025bayesian, nolan2025efficient}. In particular, latent-variable and factor-based formulations have been used to reduce dimensionality and capture shared structure across functional observations \citep{li2023latent,wakayama2024spatiotemporal}. These approaches enable modeling of high-dimensional functional data through low-dimensional latent representations, facilitating both interpretation and inference. Recent developments include Bayesian covariance regression and functional mixed membership models, which allow for rich dependence structures and subject-level heterogeneity \citep{shamshoian2025bayesian, marco2024functional}. At the same time, there has been growing interest in combining latent variable models with predictive frameworks, particularly for classification tasks. For example, Bayesian logistic regression and related latent-variable-based classification approaches provide a natural probabilistic way to link latent representations to outcomes \citep{polson2013bayesian, mauri2025factor}. Such joint modeling strategies allow simultaneous estimation of latent structure and predictive relationships, leading to improved interpretability and potentially better generalization compared to two-stage procedures.

These challenges are particularly pronounced in the study of autism spectrum disorder (ASD), where behavioral and physiological signals often exhibit complex temporal dynamics and substantial heterogeneity across individuals \citep{RN38, trevisan2018facial}. Recent work has explored the role of modeling facial dynamics in ASD populations, where differences in expression intensity, timing, and coordination may reflect underlying variability in social and affective processing. However, the majority of existing approaches either focus on static images or treat prediction as a separate downstream task, limiting their ability to fully exploit the presence and the structure of functional data \citep{ji2025hugging,alam2025robust}. Thus, these latent-variable and dynamical modeling approaches can be used to capture these structured temporal patterns and inter-individual heterogeneity even if the sample size is too small for more standard data-hungry machine-learning techniques \citep{Stratou2013, li2019facial, li2020facial}.

In addition, advances in human--robot interaction (HRI) and affective computing have enabled the collection of high-resolution facial expression data in controlled experimental settings \citep{heinisch2024physiological, batra2026rfm}. These data, often represented through time-varying facial action unit (AU) intensities, provide a rich source of information about social and emotional processing \citep{grossman2013emotional, trevisan2018facial}. However, they also present significant modeling challenges due to their high dimensionality, temporal structure, and strong dependencies across AUs and experimental conditions.

In this work, we propose a hierarchical Bayesian multivariate additive functional mixed model \citep{scheipl2015functional,goldsmith2016assessing} that jointly captures multilevel dependence in functional data and performs classification through an embedded logistic regression layer. The model decomposes observed functional trajectories into a low-dimensional set of latent factors \citep{samsul2025dynamic,tavakoli2025factor}, including global subject-level latent trait effects. To address rotational non-identifiability inherent in factor models, we introduce a soft orthonormalization prior on the loading functions, which stabilizes estimation toward a learned orthonormal basis.

A key feature of the proposed approach is the integration of the classification mechanism within the generative model. By linking the global latent traits to ASD status through a logistic regression layer, the model induces a data-driven orientation of the latent space aligned with the classification task. This joint formulation allows the latent representation to be directly interpretable in terms of ASD risk, while appropriately accounting for within-subject variability through latent components that may be weakly associated with ASD status.

Our method has several advantages. First, it enables simultaneous modeling of complex functional data and classification outcomes within a unified probabilistic approach. Second, it improves identifiability and interpretability of latent components through structured priors and joint estimation. Third, we use a Variational Bayes algorithm that allows for scalable inference in high-dimensional settings, making the approach suitable for modern functional datasets. Finally, it yields subject-level probabilistic risk scores, facilitating both classification and risk stratification.

The remainder of the paper is organized as follows. Section~\ref{sec:motivation} provides details on the emotion replication experiments and a dataset. Section~\ref{sec:model} introduces the hierarchical Bayesian functional model. Section~\ref{sec:estimation} describes estimation and inference procedures for our methodology. 
In Section~\ref{sec:Simulation Study} we consider a simulation study to evaluate the performance of the proposed classification method under controlled conditions. Section~\ref{sec:results} presents results from the analysis of the HRI experiments, showing strong out-of-sample predictions for our methodology. Section~\ref{sec:discussion} concludes with a discussion of implications and future research.

\section{Emotion replication experiments and dataset}
\label{sec:motivation}

The Human-Robot Interaction (HRI) dataset used in this study was collected as part of the National Science Foundation project “Adaptive Partnership for the Robotic Treatment of Autism” \citep{NSF1838808}. The study involved 34 neurologically typical (NT) children (control group) and 21 high-functioning children with autism spectrum disorder (ASD), all between 8 and 12 years of age. Participants were asked to imitate four facial expressions (Angry, Happy, Sad, and Surprised) displayed by a humanoid robot named Milo \citep{acapelaGroup} as shown in Figure~\ref{fig:Milo}, with a Neutral expression inserted between stimuli to separate each task. Each expression was displayed for approximately three seconds, resulting in about 232 time points of AU intensity measurements per stimulus. Facial muscle activity was recorded 
by video and processed
using the OpenFace software \citep{Amos2016,Baltrušaitis2015}, which automatically detects 17 facial AUs corresponding to specific muscle groups as shown in Table~\ref{tab:AU_muscles}. AU intensity represents the estimated
magnitude of visible facial movements resulting from the
activation of corresponding facial muscles or muscle groups.
Intensity scores range continuously from 0 (no detectable
activation) to 5 (maximum estimated intensity). For illustration purposes, Figure~\ref{fig:AU04 Intensities} provides a visual representation of intensity data on AU04 (brow lowerer) for one neurotypical and one ASD-diagnosed subject across the four emotions. Some AU measurements were missing for a subset of subjects due to technical limitations in facial-landmark detection by OpenFace. These missing values are assumed to be missing at random. Because the experiment followed a highly controlled protocol with consistent timing across subjects, phase variability in the functional trajectories was minimal, and no registration procedure was required prior to analysis.

\section{Bayesian Joint Classification and Hierarchical Functional Model
}
\label{sec:model}
In this section, we provide details of the model structure and its parameters. 
Our main purpose is to develop a hierarchical Bayesian functional modeling framework that captures multiple sources of variability in the data. Within this approach, the observed AU intensity curves are modeled through a low-dimensional set of latent functional components (a population-level emotion–AU mean, a subject-specific latent trait capturing stable individual differences) that describe the shared temporal dynamics of facial expressions in human-robot imitation experiments. 
To capture coordinated facial responses across AUs within each emotion, we introduce AU- and emotion-specific regression matrices that map shared emotion-state effects into AU-specific score deviations. 
This hierarchical structure separates stable subject characteristics from emotion-driven responses. 
The functional curves provide information to an ASD classification model through the latent factor scores, which serve as predictors in a logistic regression classifier.

\subsection{Hierarchical Functional Model}

Let $Y_{ijk}(t)$ denote the observed intensity of action unit (AU) $k=1,\ldots,K$ for subject $i=1,\ldots,I$ during emotion stimulus $j=1,\ldots,J$ at time $t \in [0,T]$ with $T=232$ densely measured time points. Following the framework of multivariate additive functional mixed models \citep{scheipl2015functional,goldsmith2016assessing}, we represent the functional trajectories $\boldsymbol{Y}_{ijk} \in \mathbb{R}^T$ using a latent factor modeling technique \citep{bartholomew2011latent}.
Let 
$\mathbf{F}
=
\left[
\mathbf{f}_0 ,
\mathbf{F}_{\star}
\right]  
$ denote the loading matrix, whose columns represent evaluations of $(D+1)$ latent basis functions at the observed time points. In this notation  $\mathbf{f}_0=\mathbf{F}_{[,1]}\in
\mathbb{R}^{T\times 1}$ and $\mathbf{F}_{\star}
=
\mathbf{F}_{[,2:(D+1)]}
\in
\mathbb{R}^{T\times D}$ denote the shared baseline function (i.e., functional intercept) and the shared latent loading functions, respectively, common to all subjects, emotions, and Action Units. Let $\boldsymbol{\lambda}_{ijk}
=
(1,\tilde{\lambda}_{ijk,1},\ldots,\tilde{\lambda}_{ijk,D})^\top
\in\mathbb{R}^{D+1}$
be the augmented latent score vector specific to subject $i$, emotion stimulus $j$, and action unit $k$.
Then the observed intensity curves and latent score vectors are modeled as follows:

\begin{equation}
\mathbf{Y}_{ijk}
=
\mathbf{f}_0
+
\mathbf{F}_{\star}\tilde{\boldsymbol{\lambda}}_{ijk}
+
\boldsymbol{\varepsilon}_{ijk},
\qquad
\boldsymbol{\varepsilon}_{ijk}
\sim
\mathcal{MVN}_T
\left(
\mathbf0,
\sigma_y^2\mathbf I
\right)
\label{eq:Y_new}
\end{equation}
\begin{equation}
\tilde{\boldsymbol{\lambda}}_{ijk}
=
\boldsymbol{\xi}_{jk}
+
\mathbf B_{jk}\boldsymbol{\theta}_i
+
\boldsymbol{\eta}_{ijk},
\qquad
\boldsymbol{\eta}_{ijk}
\sim
\mathcal{MVN}_D
\left(
\mathbf0,
\sigma_\lambda^2\mathbf I
\right).
\label{eq:lyambda_new}
\end{equation}
 
Here,
$\boldsymbol{\xi}_{jk}\in\mathbb{R}^{D}$
represents the population mean score vector for emotion $j$ and AU $k$, capturing systematic differences
in facial responses across AUs and emotions.
The vector $\boldsymbol{\theta}_i\in\mathbb{R}^{D}$
represents subject-specific latent traits shared across
all AU and emotion trajectories, accounting for
individual differences in facial expressiveness and
response patterns.
The regression matrix
$\mathbf{B}_{jk}\in\mathbb{R}^{D\times D}$
determines how these shared traits contribute to
AU- and emotion-specific deviations,
thereby allowing the model to capture
dependence across trajectories from the same subject. The latent residual vector
$\boldsymbol{\eta}_{ijk}\in\mathbb{R}^{D}$
captures trajectory-specific variation in the latent
scores not explained by the population mean or
subject-specific traits, with variance parameter
$\sigma_{\lambda}^{2}$.
Finally,
$\boldsymbol{\varepsilon}_{ijk}\in\mathbb{R}^{T}$
represents residual variation (measurement error) in the observed AU
intensity trajectory not explained by the latent
functional representation, with variance parameter
$\sigma_y^{2}$.

Thus, our hierarchical latent score model can be expressed through the following decomposition:
\begin{equation}
\begin{aligned}
\mathbf{Y}_{ijk}
&=
\mathbf{f}_0
+
\mathbf{F}_{\star}\boldsymbol{\xi}_{jk}
+
\mathbf{F}_{\star}\mathbf{B}_{jk}\boldsymbol{\theta}_{i}
+
\mathbf{F}_{\star}\boldsymbol{\eta}_{ijk}
+
\boldsymbol{\varepsilon}_{ijk}.
\end{aligned}
\label{eq:functional_decomposition}
\end{equation}
In this characterization, it is clear that $\mathbf{f}_0$ denotes the shared baseline functional trajectory common to all curves, $\mathbf{F}_{\star}\boldsymbol{\xi}_{jk}$ represents the population-level effect for each emotion--Action Unit combination, and $\mathbf{F}_{\star}\mathbf{B}_{jk}\boldsymbol{\theta}_{i}$ captures subject-specific deviations through the latent trait vector. The term $\mathbf{F}_{\star}\boldsymbol{\eta}_{ijk}$ models residual curve-to-curve variability not explained by the population or subject-level effects, while $\boldsymbol{\varepsilon}_{ijk}$ accounts for measurement error associated with each individual time point. This decomposition separates the observed functional trajectories into interpretable sources of variability while preserving a parsimonious low-dimensional latent representation.

Having established the model, the next step is to specify prior distributions for the elements of loading functions and latent parameters. For latent trait distributions, we assume Gaussian priors of the form:
\begin{align}
\boldsymbol{\theta}_i &\sim \mathcal{MVN}_D(\mathbf{0}, \mathbf{R}_{\theta}),\nonumber
\label{eq:2}
\end{align}
where $\mathbf{R}_{\theta}=\mathbf{I}_{\theta}$ is the identity correlation  matrix. By fixing the latent trait covariance matrix to identity we establish a common coordinate system for the latent trait. In this case, all 
dependence across the curves is learned through the latent trait realizations themselves and through the regression matrices. 
 Other priors on the elements in the latent score model for $\tilde{\boldsymbol{\lambda}}_{ijk}$ are given by:
\begin{equation}
\boldsymbol{\xi}_{jk} \sim \mathcal{MVN}_D(\mathbf{0}, \sigma_\xi^2 \mathbf{I}_D).\nonumber
\label{eq:xi}
\end{equation}
\begin{equation}
B_{jk}[u,v] \sim\mathcal{N}(0, 1),\nonumber
\label{eq:beta}
\end{equation}
 where $\sigma_\xi^2=2^2$ is a fixed scale parameter. 
 Both choices represent relatively non-informative structures for the mean vector and latent-trait regression coefficient matrix.

Additional hyperparameters are set to $\alpha = 0.1$ and $\beta = 0.1$ for inverse-gamma priors for $\sigma_{y}^{2} 
\sim \mathrm{IG}(\alpha,\beta)$ and $
\sigma_{\lambda}^{2} 
\sim \mathrm{IG}(\alpha,\beta)$. These values are used consistently across all models. The latent dimensionality $D$ is assumed fixed. We discuss the selection of $D$ later.


To encourage smooth latent loading functions while improving the identifiability of the latent factor representation, we specify a prior for the loading matrix that combines a Gaussian random walk prior \citep{Gelman2013bayesian} with a soft orthonormalization penalty. 
The intercept function $\mathbf{f}_0$ represents the overall
mean temporal pattern shared across AU intensity trajectories.
Its prior is specified conditionally through a random walk governed by 
\begin{equation}
f_0[t] \sim
\begin{cases}
\mathcal{N}(0,2^2), & t=1,\\[0.1cm]
\mathcal{N}\left(f_0[t-1],\sigma_F^2\right),
& t=2,\ldots,T.
\end{cases}
\label{eq:f0_random_walk}
\end{equation}

Conditional on the smoothness parameter $\sigma_F$, this prior density is given by
\begin{equation}
p(\mathbf f_0)
=
\phi\left(f_0[1];0,2^2\right)
\prod_{t=2}^{T}
\phi\left(
f_0[t];f_0[t-1],\sigma_F^2
\right),
\label{eq:prior_f0}
\end{equation}

where $\phi(x;\mu,\sigma^2)$ denotes the normal density
with mean $\mu$ and variance $\sigma^2$.

The latent loading functions, represented by the columns
of $\mathbf{F}_{\star}$, characterize the temporal patterns
of variation around the overall mean trajectory.
For each loading function $d=1,\ldots,D$, we specify a similar smooth process
\begin{equation}
F_{\star}[t,d] \sim
\begin{cases}
\mathcal{N}(0,1), & t=1,\\[0.1cm]
\mathcal{N}\left(F_{\star}[t-1,d],\sigma_F^2\right),
& t=2,\ldots,T,
\end{cases}
\quad d=1,\ldots,D.
\label{eq:Fstar_random_walk}
\end{equation}

The conditional density for a single column in this case is given by the following prior $p_{\mathrm{RW}}(\mathbf{F}_{\star d}) = \phi(F^\star_{1,d})\prod_{t=2}^T \phi(F^\star_{t,d}\mid F^\star_{t-1,d})$
with the prior for the full matrix $p_{\mathrm{RW}}(\mathbf{F}_{\star}) =\prod_{d=1}^D p_{\mathrm{RW}}(\mathbf{F}_{\star d}) $.

Expressions (\ref{eq:f0_random_walk}) and (\ref{eq:Fstar_random_walk}) share the random-walk standard deviation
$\sigma_F$, which is assigned a half-Cauchy prior,
$\sigma_F\sim\mathrm{Cauchy}^{+}(0,1)$ with density $p(\sigma_F)\propto (1+\sigma_F^2)^{-1}$, $\sigma_F>0$.
Smaller values of $\sigma_F$ favor smoother temporal
trajectories, whereas larger values allow greater
local variation.

 Although the Gaussian random walk prior $p_{\mathrm{RW}}$ enforces temporal smoothness, it does
not eliminate the rotational ambiguity inherent in latent factor models \citep{li2023latent, tavakoli2025factor}. To improve identifiability of the latent factor representation, we specify a prior that includes a soft orthonormalization constraint on the non-intercept columns of $\mathbf{F}$. We do so by imposing a quadratic
penalty on deviations of
$\mathbf F_\star^\top\mathbf F_\star$
from the identity matrix $\mathbf I$. The resulting conditional
prior density becomes
\begin{equation}
\begin{aligned}
p(\mathbf F_\star)
&\propto
p_{\mathrm{RW}}(\mathbf F_\star)\times
\exp\left\{
-\frac{1}{2\tau_{\mathrm{orth}}^2}
\left\|
\mathbf F_\star^\top\mathbf F_\star
-\mathbf I_D
\right\|_F^2
\right\},
\end{aligned}
\label{eq:prior_F_star}
\end{equation}

where parameter $\tau^2_{\mathrm{orth}}$ controls how close to orthonormal $\mathbf F_\star$ will be and $\|\cdot\|_F$ denotes the Frobenius norm.

Following the general principle of Bayesian constraint
relaxation \citep{duan2020bayesian} and related approaches
for modeling nearly mutually orthogonal processes
\citep{matuk2022bayesian}, our formulation penalizes
deviations from orthonormality without imposing an exact
constraint. This approach preserves flexibility in the
latent representation while avoiding computational
bottlenecks associated with restricting
$\mathbf{F}_{\star}$ to the support of orthonormal matrices \citep{shamshoian2022bayesian}.
The strength of the penalty is controlled by the
standard deviation parameter $\tau_{\mathrm{orth}}$,
which was fixed at $0.025$ in our analysis to encourage
approximate orthonormality.

We next establish the propriety of the joint prior constructed from (\ref{eq:prior_f0}) and  (\ref{eq:prior_F_star}). Let us define $R(\mathbf{F}_{\star})
=\frac{1}{2\tau_{\mathrm{orth}}^{2}}
\left\|
\mathbf{F}_{\star}^{\top}
\mathbf{F}_{\star}
-
\mathbf{I}_{D}
\right\|_{F}^{2}$ as the penalty term. Since
$
R(\mathbf{F}_{\star})\ge0,
$
it follows that 
\begin{equation*}
Z
=
\int
p(\mathbf{f}_0)
p_{RW}(\mathbf{F}_{\star})
e^{-R(\mathbf{F}_{\star})}
\,d\mathbf{F}
\le
\int
p(\mathbf{f}_0)
p_{RW}(\mathbf{F}_{\star})
\,d\mathbf{F}
=
1,
\label{eq:prior_normalization}
\end{equation*}
because both Gaussian random walk priors are proper probability
distributions. Furthermore, $Z>0$, since the exponential penalty is strictly positive for every
$\mathbf{F}_{\star}$. Consequently, $0<Z\le1$, and the joint normalized prior
\begin{equation*}
p(\mathbf{F})
=
\frac{1}{Z}
p(\mathbf{f}_0)
p_{RW}(\mathbf{F}_{\star})
\exp
\left\{
-
\frac{1}{2\tau_{\mathrm{orth}}^{2}}
\left\|
\mathbf{F}_{\star}^{\top}
\mathbf{F}_{\star}
-
\mathbf{I}_{D}
\right\|_{F}^{2}
\right\}
\end{equation*}
satisfies
$\int
p(\mathbf{F})
\,d\mathbf{F}
=
1$, yielding a well-defined proper distribution.

\subsection{Logistic Regression Model for ASD Classification}

To relate the latent subject-specific traits to ASD status, we incorporate a logistic regression model at the subject level. Let $\mathrm{Z}_i \in \{0,1\}$ denote the diagnostic status of subject $i$, where $\mathrm{Z}_i = 1$ indicates an autism diagnosis. Conditional on the latent trait vector $\boldsymbol{\theta}_i \in \mathbb{R}^D$, we model
\begin{equation*}
\mathrm{Z}_i \mid{\theta}_i\sim \mathrm{Bernoulli}(p_i),
\quad\text{with} \quad  \mathrm{logit}(p_i) 
= \alpha_0 + \boldsymbol{\alpha}^\top \boldsymbol{\theta}_i,
\end{equation*}
where $p_i$ is the probability of an autism diagnosis, $\alpha_0$ is the intercept term, and $\boldsymbol{\alpha} \in \mathbb{R}^D$ is the vector of regression coefficients for the logistic regression. 
Weakly informative priors are assigned to the logistic regression parameters:
\begin{equation*}
\left\{
\begin{array}{ll}
\alpha_0
\sim \mathcal{N}(0,\, 2.5^2), \\[0.2cm]

\boldsymbol{\alpha}
\sim \mathcal{MVN}_D\!\left(\mathbf{0},\, 1.5^2 \mathbf{I}_D\right).
\end{array}
\right.
\label{eq:logistic_priors}
\end{equation*}

These priors regularize the regression coefficients while allowing sufficient flexibility to capture meaningful associations between the latent traits and diagnostic status. In particular, the prior on $\alpha_0$ centers the baseline log-odds of diagnostic status at zero with moderate uncertainty.
The prior on $\boldsymbol{\alpha}$ provides light shrinkage on the coefficients toward zero, reducing the risk of overfitting, especially in high-dimensional latent spaces.

Under this formulation, each coefficient $\alpha_d$ represents the change in log-odds of ASD diagnosis associated with a one-unit increase in the corresponding latent trait $\theta_{i,d}$. Since the latent traits are standardized through a correlation-only prior, these effects can be interpreted as changes in log-odds per approximately one standard deviation increase in the latent trait. Thus, the logistic regression layer can provide a direct probabilistic link between the learned latent representation of functional behavior and ASD classification, while separating stable subject-level effects from transient emotion-specific variability.

\subsection{Joint Structure Across Curves}


In our model (\ref{eq:functional_decomposition}), the dependence across the $JK$ curves of individual $i$ is governed by the latent trait 
$\boldsymbol{\theta}_i$.  Here, we consider the implied joint structure across the curves of the same individual. 
Let $\mathbf{a}_{jk}=\mathbf{f}_0+\mathbf{F}_\star\boldsymbol{\xi}_{jk}$, $\mathbf{B}^{Y}_{jk}=\mathbf{F}_\star\mathbf{B}_{jk}
$, and $\mathbf{C}=
\sigma_\lambda^2\mathbf{F}_\star\mathbf{F}_\star^\top+
\sigma_y^2\mathbf{I}_T$.
Then the distribution for the $\boldsymbol{Y}_{ijk}$ curve can be expressed as
\begin{equation*}
\boldsymbol{Y}_{ijk}\mid \boldsymbol{\theta}_i
\sim
\mathcal{MVN}_T
\left(
\mathbf{a}_{jk}
+
\mathbf{B}^{Y}_{jk}\boldsymbol{\theta}_i,
\;
\mathbf{C}
\right).   
\end{equation*}
We can then stack all observed curves for subject $i$ into one long vector: 
$\mathbf{Y}_i^\ast
=
\begin{pmatrix}
\boldsymbol{Y}_{ij_1k_1}^\top,
\boldsymbol{Y}_{ij_2k_2}^\top,
\cdots,
\boldsymbol{Y}_{ij_Mk_M}^\top
\end{pmatrix}^\top
\in \mathbb{R}^{MT}$, where $M$ is the number of observed emotion--AU curves for subject $i$, and define the stacked mean vector as
$\mathbf{a}
=
\begin{pmatrix}
\mathbf{a}_{j_1 k_1}^\top,
\mathbf{a}_{j_2 k_2}^\top,
\cdots,
\mathbf{a}_{j_M k_M}^\top
\end{pmatrix}^\top$ and the stacked design matrix as 
\begin{align}\mathbf{B}
=
\begin{bmatrix}
\mathbf{B}^{Y}_{j_1k_1}\\
\mathbf{B}^{Y}_{j_2k_2}\\
\vdots\\
\mathbf{B}^{Y}_{j_Mk_M}
\end{bmatrix}
=
\begin{bmatrix}
\mathbf{F}_\star\mathbf{B}_{j_1k_1}\\
\mathbf{F}_\star\mathbf{B}_{j_2k_2}\\
\vdots\\
\mathbf{F}_\star\mathbf{B}_{j_Mk_M}
\end{bmatrix}. \nonumber
\end{align}
The joint residual covariance matrix given $\boldsymbol{\theta}_i$ is block diagonal: $\mathbf{C}
=
\operatorname{blockdiag}(\mathbf{C},\ldots,\mathbf{C})
\in \mathbb{R}^{MT\times MT}$. Therefore, the subject-level likelihood can be written as
\begin{equation}
\mathbf{Y}_i^\ast \mid \boldsymbol{\theta}_i
\sim
\mathcal{MVN}_{MT}
\left(
\mathbf{a}+\mathbf{B}\boldsymbol{\theta}_i,
\mathbf{C}
\right),
\label{eq:ystar_given_theta}
\end{equation}
and we can recover the joint distribution of the collection of all curves $\mathbf{Y}_i^\ast$ by marginalizing out the latent trait $\boldsymbol{\theta}_i
\sim
\mathcal{MVN}_D(\mathbf{0},\mathbf{R}_{\theta})$.

This is an $MT$-dimensional normal distribution, and for simplicity, we describe the component parts.  The distribution of a single curve is provided by
\begin{equation*}
\mathbf{Y}_{ijk}
\sim
\mathcal{MVN}_T
\left(
\mathbf{a}_{jk},
\;
\mathbf{B}_{jk}^{Y}
\mathbf{B}_{jk}^{Y\top}
+
\mathbf{C}
\right),
\label{eq:marginal_single_curve}
\end{equation*}
where the covariance  can be further written as
\begin{equation*}
\operatorname{Var}(\mathbf Y_{ijk})
=
\mathbf F_\star
\mathbf B_{jk}
\mathbf B_{jk}^{\top}
\mathbf F_\star^{\top}
+
\sigma_\lambda^2
\mathbf F_\star\mathbf F_\star^{\top}
+
\sigma_y^2\mathbf I_T
\label{eq:marginal_variance_curve}
\end{equation*}
to clarify the decomposition in terms of the latent-feature-related variability, the differences associated with the particular $(j,k)$ curve, and the time-specific measurement error.
For two different emotion–AU curves $(j,k)\neq(j',k')$
 from the same subject, the covariance is given by
\begin{equation*}
\begin{aligned}
\operatorname{Cov}
\left(
\mathbf{Y}_{ijk},
\mathbf{Y}_{ij'k'}
\right)=
\mathbf{B}_{jk}^{Y}
\mathbf{B}_{j'k'}^{Y\top}
=
\mathbf F_\star
\mathbf B_{jk}
\mathbf B_{j'k'}^{\top}
\mathbf F_\star^{\top}.
\end{aligned}
\label{eq:cross_curve_covariance}
\end{equation*}


In addition to obtaining the joint distribution of the full set of curves, we also consider the conditional distribution for the latent trait $\boldsymbol{\theta}_i$ given the curves $\mathbf{Y}_i^\ast$.  As we show in the next section, this plays an important role in classification when we have the observed curves and the ASD status is unknown.
Combining $\boldsymbol{\theta}_i
\sim
\mathcal{MVN}_D(\mathbf{0},\mathbf{R}_{\theta})$ and \eqref{eq:ystar_given_theta}, we have
\begin{equation*}
\boldsymbol{\theta}_i\mid \mathbf{Y}_i^\ast
\sim
\mathcal{MVN}_D(\mathbf{m}_i,\mathbf{V}_i),
\end{equation*}
where 
$\mathbf{V}_i=
\left(
\mathbf{R}_{\theta}^{-1}
+\mathbf{B}^\top
\mathbf{C}^{-1}
\mathbf{B}
\right)^{-1}$ and
$\mathbf{m}_i=
\mathbf{V}_i
\mathbf{B}^\top
\mathbf{C}^{-1}
\left(
\mathbf{Y}_i^\ast-\mathbf{a}
\right)$.
Thus, the closed-form posterior mean of the global latent trait is
\begin{equation*}
E(\boldsymbol{\theta}_i\mid \mathbf{Y}_i^\ast)
=
\mathbf{m}_i
=
\left(
\mathbf{R}_{\theta}^{-1}
+
\mathbf{B}^\top
\mathbf{C}^{-1}
\mathbf{B}
\right)^{-1}
\mathbf{B}^\top
\mathbf{C}^{-1}
\left(
\mathbf{Y}_i^\ast-\mathbf{a}
\right).
\label{eq: theta mean}
\end{equation*}

\section{Posterior Inference and Classification}
\label{sec:estimation}

\subsection{Variational Bayes Model Fitting}

Let $\pmb{\Phi}$ denote the collection of all unknown model parameters, including the latent traits, loading functions, regression coefficients, and variance components.  
Further, define $\mathcal{D}=\{(\mathbf{Y}_i, z_i): i=1,\ldots,I\}$ to be the full data, where $\mathbf{Y}_i$ denotes the collection of functional AU trajectories for subject $i$ and $z_i\in\{0,1\}$ denotes the diagnostic label, with $z_i=1$ corresponding to ASD.
Posterior inference is based on the posterior distribution
$ p(\pmb{\Phi} \mid \mathcal{D})$, which is analytically intractable due to the hierarchical and high-dimensional structure of the model.

To obtain fast approximate posterior inference, we employ Variational Bayes (VB), which approximates the posterior distribution by a tractable parametric family and minimizes the Kullback--Leibler divergence to the true posterior \citep{blei2017variational,kucukelbir2017automatic}. Specifically, we use automatic differentiation variational inference (ADVI) implemented in \texttt{Stan} \citep{carpenter2017stan}, which optimizes the evidence lower bound (ELBO) via a stochastic gradient method with a mean-field approximation.

To improve numerical stability and to better approximate normality, AU intensity measurements are transformed from their original interval $[0,5]$ by applying the logit link to the unit-scaled intensity with a small offset to avoid boundary values. This transformation stabilizes optimization and ensures that inverse-transformed predictions remain within the valid range. That is, we model $\mathbf Y_{ijk}(t)=g(\tilde{\mathbf Y})
=
\operatorname{logit}\left(
\frac{\tilde{\mathbf Y}/5+c}{1+2c}
\right)$ for $c=0.01$ with $\tilde{\mathbf Y}$ denoting the OpenFace-reported intensities.

The VB optimization was run for 45{,}000  iterations, and posterior summaries were obtained from 1{,}000 draws from the variational approximation. Parameter estimates, latent scores, and mean functional trajectories were computed using posterior means, with the inverse transformation $g^{-1}(\cdot)$ applied to return results to the original data scale. We would like to emphasize the fact that, while the mean-field VB provides computational efficiency and scalability, it is known to underestimate posterior uncertainty in many settings and may not fully capture complex posterior structures \citep{blei2017variational,Gelman2013bayesian}. 
We will utilize posterior predictive techniques to assess the extent to which uncertainty underestimation may be present in our setting.

To determine the appropriate latent dimension $D$,
we fit a series of candidate models with different
values of $D$ using a training dataset.
Although comparing evidence lower bounds (ELBOs)
is a commonly used approach for model selection
within variational inference frameworks
\citep{blei2017variational, zhang2024bayesian},
our primary objective was to identify the latent
representation that provided the best classification
performance. Therefore, predictive performance across the candidate models were
evaluated using the training dataset based on
the Area Under the Receiver Operating Characteristic
Curve (AUC).
As the latent dimension increases, the within-sample AUC will correspondingly increase, and we choose the value of $D$ at which this increase begins to plateau.

A Lenovo Legion T7 34IRZ8 desktop computer (Model: MT\_90V7\_BU\_Lenovo \_FM) equipped with an Intel Core i9-13900K CPU, 64 GB RAM, NVIDIA GeForce RTX 4080 GPU, running Windows 11 Pro (64-bit) was used for all calculations without any parallelization methods such as data partitioning or GPU acceleration.
 
\subsection{Classification}
\label{sec:classification}
We summarize model outputs in terms of subject-level ASD risk scores, defined as the estimated posterior probability of ASD for each individual. These probabilities provide a continuous measure of risk that reflects classification uncertainty and aligns with the increasingly recognized need for dimensional and probabilistic characterization of ASD \citep{apa2022dsm5tr}. For practical classification, a threshold-based rule  can be applied to convert risk scores into binary outcomes (e.g., autistic vs.\ neurotypical), with commonly used thresholds such as 0.5 or data-driven cutoffs selected to balance sensitivity and specificity \citep{James2013}. This dual framework enables both probabilistic interpretation through risk scoring and classification through thresholding, facilitating a more nuanced assessment of model performance and individual-level risk.


To evaluate out-of-sample classification performance, we used a stratified $K$-fold cross-validation algorithm \citep{hastie2009elements, James2013}. 
%
The subjects were partitioned into $K$ approximately balanced folds, $\mathcal{I}_1,\ldots,\mathcal{I}_K$, where
$\bigcup_{k=1}^K \mathcal{I}_k=\{1,\ldots,I\}$,
and
$\mathcal{I}_k\cap \mathcal{I}_{k'}=\emptyset$, with stratification used to approximately preserve the 
autistic/neurotypical
class proportions within each fold.
For fold $k$, the training and test sets are defined as $\mathcal{D}^{(-k)}
=\{(\mathbf{Y}_i,z_i): i\notin \mathcal{I}_k\}$ and
$\mathcal{D}^{(k)}
=
\{(\mathbf{Y}_i,z_i): i\in \mathcal{I}_k\}$.
The classification model is fit using the training set $\mathcal{D}^{(-k)}$, yielding $S$ posterior samples of the model parameters,
\begin{align}
\pmb{\Phi}^{(s,-k)} \sim p(\pmb{\Phi}\mid \mathcal{D}^{(-k)}),
\qquad s=1,\ldots,S,  \nonumber  
\end{align}
where $p(\pmb{\Phi}\mid \mathcal{D}^{(-k)})$ represents the VB approximation based on the $\mathcal{D}^{(-k)}$ dataset. Each $\pmb{\Phi}$ sample includes the draw of the loading matrix, latent scores of the training data, regression matrices, variance parameters, and logistic regression coefficients.

For each held-out subject $i\in \mathcal{I}_k$, samples of $\boldsymbol{\theta}_i$ are not available  from the VB fit since this individuals data were not part of the training set $\mathcal{D}^{(-k)}$. So, at each draw of $\pmb{\Phi}$, the posterior mean latent trait is estimated from the subject's observed functional curves,
\begin{align}
\widehat{\boldsymbol{\theta}}_i^{(s,-k)}
=
E\left(\boldsymbol{\theta}_i^{(s)} \mid \mathbf{Y}_i,\mathcal{D}^{(-k)}\right)=\left(
\mathbf{R}_{\theta}^{-1}
+
\mathbf{B}^\top
\mathbf{C}^{-1}
\mathbf{B}
\right)^{-1}
\mathbf{B}^\top
\mathbf{C}^{-1}
\left(
\mathbf{Y}_i^\ast-\mathbf{a}
\right),
\label{eq: theta estimated}
\end{align}
using the values of $\mathbf{a}$, $\mathbf{B}$, $\mathbf{C}$ from sample $s.$

For the $s^{th}$ sample, the predicted probability of ASD is then obtained from the logistic classifier:
\begin{equation*}
\widehat{p}_i^{(s,-k)}
=
\operatorname{logit}^{-1}
\left(
\widehat{\alpha}_0^{(s,-k)}
+
\widehat{\boldsymbol{\alpha}}^{(s,-k)\top}
\widehat{\boldsymbol{\theta}}_i^{(s,-k)}
\right). 
\end{equation*}
The mean predicted probability of ASD may be obtained by averaging over the posterior samples:
\begin{equation}
\widehat{p}_i^{(-k)}
=
\frac{1}{S}
\sum_{s=1}^S
\operatorname{logit}^{-1}
\left(
\widehat{\alpha}_0^{(s,-k)}
+
\widehat{\boldsymbol{\alpha}}^{(s,-k)\top}
\widehat{\boldsymbol{\theta}}_i^{(s,-k)}
\right).
\label{eq:pi logit}
\end{equation}
Credible intervals for $\widehat{p}_i^{(-k)}$ can also be obtained using samples from (\ref{eq:pi logit}).

Finally, a binary class prediction is obtained by applying a threshold (possibly,  fold-specific) $c^{(-k)}$ such that  $\widehat{z}_i^{(-k)}
=
\mathbb{I}\left\{\widehat{p}_i^{(-k)} \ge c^{(-k)}\right\}$. After all folds are evaluated, cross-validated predictions are pooled across subjects: $\left\{
(z_i,\widehat{p}_i,\widehat{z}_i): i=1,\ldots,I
\right\}$, where $\widehat{p}_i=\widehat{p}_i^{(-k)}$ and $\widehat{z}_i=\widehat{z}_i^{(-k)}$ for the fold $k$ such that $i\in\mathcal{I}_k$.

Overall classification performance is summarized by accuracy, sensitivity, specificity, and AUC. AUC is computed from the pooled cross-validated probabilities, $\operatorname{AUC}
=
P\left(
\widehat{p}_{i_1} > \widehat{p}_{i_0}\mid z_{i_1}=1,z_{i_0}=0
\right)$, where $i_1$ denotes a randomly selected autistic subject and $i_0$ denotes a randomly selected non-autistic subject. Thus, AUC measures the probability that the model assigns a higher ASD risk score to an autistic subject than to a non-autistic one.

\subsection{Association between Latent Traits and ASD}

We wish to understand the differences between ASD and NT participants in our data.  To that end, we begin with posterior inference on the logistic regression coefficients.  The posterior mean $\hat{\boldsymbol{\alpha}}$ and its corresponding credible interval (CI) can be used to identify which latent traits are associated with ASD by considering the dimensions $d$ such that the CI for $\alpha_d$ excludes zero.

As the latent traits are not themselves interpretable, we  investigate how the curves provide information about latent trait $d$, particularly over those dimensions $d$ that distinguish between ASD and control participants. To that end, for each emotion \(j\), action unit \(k\), and latent dimension \(d\),  we compute the squared column norm of the corresponding regression matrix:
\begin{equation}
S_{jkd}^{(s)}
=
\sum_{r=1}^{D}
\left\{
B_{jk}^{(s)}[r,d]
\right\}^{2},
\label{eq:B_importance}
\end{equation}
where \(B_{jk}^{(s)}[r,d]\) denotes the $[r,d]^{th}$ element of the $s$th posterior draw of the emotion- and AU-specific regression matrix \(B_{jk}\). In the latent score model (\ref{eq:lyambda_new}),
the \(d\)th column of \(\mathbf{B}_{jk}\) represents the contribution of latent trait \(\theta_{id}\) to the latent score vector of the $d^{th}$ component to emotion \(j\) and action unit \(k\). Higher magnitude values in this column imply that  $\tilde{\boldsymbol{\lambda}}_{ijk}$ (and consequently $\mathbf{Y}_{ijk} (t))$ is more sensitive to changes in the $d^{th}$ latent dimension. Therefore, \(S_{jkd}^{(s)}\) summarizes the overall magnitude of this contribution across all latent-score components.

For every combination of \(j\), \(k\), and \(d\), we summarize the posterior distribution of \(S_{jkd}\) in (\ref{eq:B_importance}) using its posterior mean \(\hat{S}_{jkd}\) and its \(95\%\) credible interval. Emotion--AU combinations were ranked within each important latent dimension according to the posterior mean of \(S_{jkd}\), and the combinations with the largest values were interpreted as those most strongly associated with that latent trait.




\subsection{Model Validation through Posterior Predictive Checks}
Model validation was performed using posterior predictive checks. 
Of particular interest is how well our approach recovers group-related differences, since the model structure assumes the differences between the curves for ASD and NT subjects arise only through the differences in their latent traits $\boldsymbol{\theta}_i$. 
With that in mind, we investigate posterior prediction performance separately for each group.

For an individual in group $Z_i=g$, we sample a new latent trait vector using a rejection sampler by sampling the pair $(\boldsymbol{\theta}_i^{\mathrm{rep}}, Z_i^{\mathrm{rep}})$ until $Z_i^{\mathrm{rep}}=g.$  
For each posterior sample $s$, we draw 
\begin{equation*}
\boldsymbol{\theta}_i^{\mathrm{rep},(s)}
\sim
\mathcal{MVN}_D(\mathbf{0},\mathbf{I}_D),
\end{equation*}
\begin{align}
Z_i^{\mathrm{rep},(s)} \sim \mathrm{Bernoulli}\!\left[
\operatorname{logit}^{-1}
\left(
\alpha_0^{(s)}
+
\boldsymbol{\alpha}^{(s)\top}
\boldsymbol{\theta}_i^{\mathrm{rep},(s)}
\right)
\right],\nonumber
\end{align}
and retain the $\boldsymbol{\theta}_i^{\mathrm{rep},(s)}$ if $Z_i^{\mathrm{rep},(s)}=g$.
Using the latent trait vector, the functional trajectories
$\widetilde{\mathbf{Y}}_{ijk}^{\mathrm{rep},(s)}$
were generated for each AU-emotion pair using the sampled model parameters according
to equations~(\ref{eq:lyambda_new}) and~(\ref{eq:Y_new}).
The replicated trajectories were subsequently transformed
back to the original AU intensity scale. For a given group $g$ and emotion-AU pair $(j,k)$, the posterior predictive distribution is approximated by taking the sampled curves $\widetilde{\mathbf{Y}}_{ijk}^{\mathrm{rep},(s)}$ across all posterior samples $s=1,\ldots,S.$


To empirically evaluate the posterior predictive performance, we obtain the posterior predictive distribution of each individual $i$ from the cross-validation estimated posterior $p(\pmb{\Phi}\mid \mathcal{D}^{(-k)})$ using the data-split $k$ where subject $i$ is in the test data.
For each individual, we obtain pointwise 50\%, 80\%, and 95\% intervals at each time $t$ based on the empirical quantiles.  
Coverage for each group and emotion-AU pair was calculated as the proportion of observed time points falling within the corresponding predictive intervals, pooled across all subjects of the diagnostic class; overall coverage by class was considered by averaging across the $JK$ curves.

\subsection{Differences in Functional Response by Class through Posterior Predictive Comparisons}

To quantify differences in facial AU intensity trajectories
between ASD and NT participants, we used posterior predictive simulations
from the fitted hierarchical model based on the selected latent dimension $D$.  Recall that the distribution of $\mathbf{Y}_{ijk}$ depends on the ASD status only through its relationship to the latent trait $\boldsymbol{\theta}_i$, so we cannot analytically characterize the distribution of the curves given the class identifier.  However, we can summarize the distribution of the curves by group using the posterior predictive distributions.

For each posterior draw $s$, latent traits were generated for
new individuals from the hierarchical model, retaining
 $n_{\mathrm{ASD}}=21$  simulated ASD subjects and $n_{\mathrm{NT}}=34$ NT subjects,
matching the observed group sample sizes. For each simulated
individual, replicated AU trajectories were generated and
back-transformed to the original AU intensity scale.

For each emotion--AU combination $(j,k)$ and time point $t$,
the group-specific  trajectory was
calculated by averaging the replicated predictive  trajectories across individuals
within diagnostic group $g$:
\begin{equation}
\widehat{\bar{Y}}_{g,jk}^{(s)}(t)
=
\frac{1}{n_g}
\sum_{m=1}^{n_g}
Y_{m,jk}^{\mathrm{rep},(s)}(t).
\label{eq:y_quantiles}
\end{equation}

These averages were computed separately for each posterior
draw and represent means over newly simulated individuals,
rather than the observed participants.
Pointwise credible intervals for the group trajectories can be obtained from the quantiles of (\ref{eq:y_quantiles}).

Then, the
 difference in mean AU intensity
between ASD and NT groups
was calculated for each emotion--AU combination
and time point as
\begin{equation*}
\Delta_{jk}^{(s)}(t)
=
\widehat{\bar{Y}}_{\mathrm{ASD},jk}^{(s)}(t)
-
\widehat{\bar{Y}}_{\mathrm{NT},jk}^{(s)}(t).
\label{eq:posterior_difference}
\end{equation*}
Posterior predictive means, pointwise 95\% intervals,
and directional probabilities
$p\{\Delta_{jk}(t)>0\mid\mathcal{D}\}$
were estimated from the empirical distribution of
these differences, where $\mathcal{D}$ denotes the
observed data.

To summarize the overall group difference for each
emotion--AU combination, we calculated the
time-averaged difference for each posterior
predictive draw,
\begin{equation}
\bar{\Delta}_{jk}^{(s)}
=
\frac{1}{T}
\sum_{t=1}^{T}
\Delta_{jk}^{(s)}(t),
\label{eq:time_averaged_difference}
\end{equation}
to represent whether the muscle intensity was on average higher across time in ASD participants for the respective AU-emotion combination.
The posterior predictive expectation of the
time-averaged difference was approximated by
\begin{equation*}
\widehat{\bar{\Delta}}_{jk}
=
\frac{1}{S}
\sum_{s=1}^{S}
\bar{\Delta}_{jk}^{(s)}.
\label{eq:posterior_mean_difference}
\end{equation*}
The corresponding 95\%
intervals were obtained
from the empirical 2.5th and 97.5th percentiles
of $\bar{\Delta}_{jk}^{(s)}$.
Emotion--AU combinations whose intervals excluded
zero were identified as exhibiting model-implied
differences between diagnostic groups.

\subsection{Competitor Classification Methods}
\label{sec: Competitor classification methods}
We compared the five-fold cross-validation (CV) classification performance of the proposed model 
with the results obtained from  two-stage FPCA-based machine learning approaches in which
functional predictors were first reduced to FPCA score vectors and subsequently
analyzed using standard classifiers (LASSO, Elastic Net, and Ridge Regression, which are regularization methods, and a Support Vector Machine (SVM) with a radial basis function (RBF) kernel)
\citep{li2022multivariate,wang2024review}. 

For the competing FPCA-based approaches, functional principal
component (FPC) scores were first estimated separately for each emotion--AU pair
using the Principal Analysis by Conditional Estimation (PACE) method
\citep{wang2016functional} implemented in the \texttt{fdapace} R package. The
number of retained FPCs was selected to explain approximately 80\% of
the variation in each functional dataset. 
Unlike our strategy which can accommodate missing curves by predicting the latent trait in \eqref{eq: theta estimated} based on only the observed curves, these competitor methods can not handle missing FPC score as their predictors.
So, after combining the FPC scores across emotion-AU combinations, missing FPC scores were
imputed using the \texttt{mice} package \citep{van2011mice} with predictive mean
matching, prior to fitting LASSO, Elastic Net, Ridge regression, and SVM
classifiers. 
Because the FPC estimation and imputation procedures were performed
using the full dataset, these approaches may be subject to some information
leakage between training and test folds. In contrast, the proposed Bayesian
functional model estimated the variational posterior distribution using only the
training data within each cross-validation fold. The VB posterior estimation allows for missingness in the training data, and $\widehat{\boldsymbol{\theta}}_i$ in (\ref{eq: theta estimated}) is computed using the observed $\mathbf Y_{ijk}$ curves.

\section{Simulation Study}
\label{sec:Simulation Study}

\subsection{Study Design}
\label{sec:Study Design}
We conducted simulation studies to evaluate the performance of the proposed classification method.  To make the classification problem more challenging, we consider a smaller dataset with \(J=4\) emotions and \(K=3\) AUs, as there is less information (fewer curves) per individual than in the motivating HRI data.  
We compare the classification performance of our model with that of the standard FPCA+ Logistic classifier \citep{ramsay2005principal},
as described in Section \ref{sec: Competitor classification methods}. In the second study we evaluate the robustness of our method to misspecification of the latent dimension $D$  under varying classification signal strengths. 

For each simulation scenario, \(R=20\) independent replicated datasets were generated. Each replicate consisted of a training sample with \(I_{\text{train}}=55\) subjects, similar to HRI dataset and an independent test sample with \(I_{\text{test}}=500\) subjects. The larger independent test set was reused across replicates within each scenario to reduce variability in classification performance estimates \citep{hastie2000gene}.

Let $i = 1,\dots,I$ index subjects, $j = 1,\dots,4$ emotions, and $k = 1,\dots,3$ action units (AUs). Functional trajectories $Y_{ijk}(t)$ were generated on a common dense time grid $t_1=1,\dots,t_T=232$ according to (\ref{eq:functional_decomposition}). The intercept function \(f_0(t)\) was generated using cubic B-spline basis expansions (R package \texttt{splines}) with coefficients sampled independently from a Uniform\([-1,1]\) distribution to produce smooth baseline functional trajectories. Similarly, the latent loading functions
\(
\mathbf{F}_{\star}(t)\in\mathbb{R}^{D}
\)
were constructed using cubic B-spline basis functions evaluated over the common time grid. Each loading function was subsequently normalized to ensure comparable scaling across latent dimensions.

The emotion- and AU-specific means $\boldsymbol{\xi}_{jk}$ were sampled from $\mathcal{MVN_D}(\mathbf{0}, \sigma_\xi^2 \mathbf{I}_D)$. The entries $\mathbf{B}_{jk}[u,v]$ of each regression matrix  were generated from \\
$B_{jk}\sim \text{DiscreteUniform}\{-0.5,0,+0.5\}$. This construction allows positive, negative, and null associations between latent trait dimensions and observed functional trajectories. Subject-specific latent traits were generated as $\boldsymbol{\theta}_i \sim \mathcal{MVN_D}(\mathbf{0}, \mathbf{I}_D)$. The variance parameters were fixed at $\sigma_\xi=0.5,
\sigma_\lambda=0.3,\sigma_y=0.2$.

Binary class labels $Z_i \in \{0,1\}$ were generated from a logistic model based on the latent trait:
\begin{equation*}
\text{logit}\{P(Z_i = 1 \mid \boldsymbol{\theta}_i)\}
=
\alpha_0 + \alpha_1 \theta_{i1},
\end{equation*} 
where, for simplicity, only the first latent dimension (with coefficient $\alpha_1$) carries classification signal. In the competitor comparison study we considered multiple scenarios by varying the strength of the classification signal with  $\alpha_1 \in \{0.5, 1, 2\}$, corresponding to weak, moderate, and strong separation between classes. Latent features $\theta_{id}$ with $ d>1$ therefore affect the correlation between curves but are not associated with autism status. The intercept $\alpha_0$ was chosen to yield a class proportion similar to the rates in the observed data.


\subsection{Simulation Comparison with Competing Methods}

Table \ref{tab:simulation_performance} summarizes the classification performance for the FPCA + Logistic classifier and the proposed Bayesian trait model as we vary the class separation in $\alpha_1$ and the model complexity $D=1,3,5$.
Note that in this setting the proposed method is fit using the same latent feature dimension $D$ as the data generating mechanism.

\begin{table}[t]
\caption{Simulation study comparing the proposed Bayesian classifier with the FPCA + Logistic classifier. Results are reported as mean (SD) across $R=20$ replicated datasets.}
\label{tab:simulation_performance}
\centering
\scriptsize
\begin{adjustbox}{max width=1\textwidth}

\begin{tabular}{cc|cccc|cccc}
\toprule
&&
\multicolumn{4}{c|}{FPCA + Logistic}
&
\multicolumn{4}{c}{Proposed Bayesian Method} \\
\cmidrule(lr){3-6}
\cmidrule(lr){7-10}

$D$ &
$\alpha_1$ &
AUC &
BA &
Sen &
Spec &
AUC &
BA &
Sen &
Spec \\
\midrule

1 & 0.5 &
0.560 (0.040) &
0.523 (0.025) &
0.170 (0.198) &
0.876 (0.162) &
0.599 (0.050) &
0.538 (0.029) &
0.188 (0.160) &
0.887 (0.106) \\

1 & 1 &
0.694 (0.037) &
0.595 (0.053) &
0.356 (0.245) &
0.835 (0.174) &
0.742 (0.001) &
0.654 (0.026) &
0.503 (0.134) &
0.805 (0.087) \\

1 & 2 &
0.800 (0.017) &
0.700 (0.033) &
0.579 (0.166) &
0.821 (0.127) &
0.830 (0.001) &
0.744 (0.009) &
0.679 (0.095) &
0.809 (0.088) \\

\midrule

3 & 0.5 &
0.577 (0.043) &
0.543 (0.032) &
0.251 (0.148) &
0.836 (0.130) &
0.590 (0.047) &
0.542 (0.031) &
0.231 (0.148) &
0.853 (0.118) \\

3 & 1 &
0.673 (0.028) &
0.606 (0.027) &
0.456 (0.164) &
0.756 (0.134) &
0.699 (0.013) &
0.618 (0.023) &
0.445 (0.150) &
0.792 (0.110) \\

3 & 2 &
0.807 (0.024) &
0.707 (0.036) &
0.610 (0.156) &
0.803 (0.124) &
0.839 (0.009) &
0.742 (0.018) &
0.662 (0.090) &
0.823 (0.068) \\

\midrule

5 & 0.5 &
0.552 (0.034) &
0.529 (0.028) &
0.243 (0.125) &
0.815 (0.094) &
0.578 (0.048) &
0.545 (0.033) &
0.276 (0.133) &
0.813 (0.091) \\

5 & 1 &
0.683 (0.046) &
0.624 (0.046) &
0.474 (0.173) &
0.774 (0.110) &
0.720 (0.033) &
0.644 (0.041) &
0.479 (0.151) &
0.809 (0.091) \\

5 & 2 &
0.762 (0.021) &
0.688 (0.026) &
0.644 (0.117) &
0.733 (0.094) &
0.779 (0.021) &
0.693 (0.021) &
0.644 (0.102) &
0.742 (0.090) \\

\bottomrule
\end{tabular}
\end{adjustbox}
\vspace{2mm}

\footnotesize
Abbreviations: AUC = Area Under the ROC Curve; BA = Balanced Accuracy; Sen = Sensitivity; Spec = Specificity.
\end{table}

Across all settings, classification performance improved as the signal strength parameter $\alpha_1$ increased from $0.5$ to $2$, indicating that stronger latent group separation resulted in improved discrimination between ASD and neurotypical subjects. In some simulation replicates, the FPCA + logistic classifier encountered complete or quasi-complete class separation in the FPCA score space, resulting in predicted class probabilities that were numerically equal or extremely close to 0 or 1. This behavior is common in small-sample logistic regression settings with highly informative predictors, but this overfitting to the training data is often associated with poor accuracy in the test data \citep{James2013}. Nevertheless, the model was retained as a standard benchmark method.  We note that this does not arise for the proposed method, as the prior distributions on the $\alpha_d$ parameters help regularize estimation of the logistic coefficients, avoiding separation issues.

For the $D=1$ setting, the proposed Bayesian trait model consistently outperformed the FPCA + Logistic approach across all scenarios. In the strong-separation scenario ($\alpha_1=2$), the Bayesian model achieved the highest overall performance with an AUC of $0.830$ and balanced accuracy of $0.744$, compared with $0.800$ and $0.700$ for FPCA + Logistic, respectively. The largest improvements were observed in sensitivity, suggesting that the Bayesian latent trait formulation more effectively identified ASD subjects while maintaining comparable specificity.

For the $D=3$ setting, increasing $\alpha_1$ again, improved performance in both methods, although the Bayesian model again showed superior overall discrimination. The Bayesian model achieved an AUC of $0.839$ and balanced accuracy of $0.742$, compared with $0.807$ and $0.707$ for FPCA + Logistic for $\alpha_1=2$. Similar trends were observed for sensitivity and specificity. However, differences between methods were smaller in lower-signal settings, particularly for $\alpha_1=0.5$.

For the $D=5$ setting, both approaches showed slightly reduced performance compared with the $D=3$ setting, suggesting that increasing dependence across curves introduces additional estimation variability, since those additional characteristics are unassociated with the clinical outcome. Nevertheless, the proposed Bayesian model continued to outperform the FPCA + Logistic classifier across most metrics. For $\alpha_1=2$, the Bayesian model achieved an AUC of $0.779$ and balanced accuracy of $0.693$, compared with $0.762$ and $0.688$ for FPCA + Logistic, respectively.

Overall, the proposed Bayesian trait model demonstrated consistently improved discrimination performance relative to the standard FPCA + Logistic classifier, particularly in moderate- and high-signal scenarios. These findings suggest that directly modeling latent subject-level structure within a hierarchical Bayesian framework provides improved representation of between-subject heterogeneity and leads to more effective classification of ASD status.

\subsection{Simulation Study of Latent-Dimension Misspecification}
\label{sec:dim_miss}

Results for a latent dimension misspecification study are provided in Table~\ref{tab:misspecification_D3}. To evaluate the robustness of the proposed Bayesian classifier to latent-dimension misspecification, datasets were generated under a true latent dimension of \(D_{\text{true}}=3\), while the fitted models assumed \(D_{\text{fit}} \in \{1,3,5\}\). Classification performance was again assessed using a test dataset of \(I_{\text{test}}=500\) individuals across $R=20$ replicated training datasets ($I_{train}=55)$ for multiple signal-strength settings controlled by \(\alpha_1\).

\begin{table}[t]
\centering
\caption{Classification performance under latent-dimension misspecification when the true data-generating dimension was \(D_{\text{true}}=3\). Results are reported as mean (SD).}
\label{tab:misspecification_D3}
\small
\resizebox{\textwidth}{!}{
\begin{tabular}{cccccccc}
\toprule
$D_{\text{true}}$ & $D_{\text{fit}}$ & $\alpha_1$ & AUC & Accuracy & Sensitivity & Specificity & Balanced Accuracy \\
\midrule

3 & 1 & 0.5 &
0.563 (0.051) &
0.642 (0.020) &
0.172 (0.163) &
0.900 (0.113) &
0.536 (0.028) \\

3 & 3 & 0.5 &
0.590 (0.046) &
0.628 (0.038) &
0.252 (0.161) &
0.834 (0.128) &
0.543 (0.033) \\

3 & 5 & 0.5 &
0.585 (0.051) &
0.630 (0.036) &
0.228 (0.147) &
0.851 (0.116) &
0.539 (0.033) \\

\midrule

3 & 1 & 1 &
0.569 (0.057) &
0.590 (0.047) &
0.237 (0.271) &
0.832 (0.230) &
0.535 (0.044) \\

3 & 3 & 1 &
0.706 (0.013) &
0.655 (0.021) &
0.452 (0.167) &
0.793 (0.114) &
0.623 (0.034) \\

3 & 5 & 1 &
0.701 (0.023) &
0.653 (0.018) &
0.450 (0.157) &
0.792 (0.108) &
0.621 (0.031) \\

\midrule

3 & 1 & 2 &
0.607 (0.022) &
0.574 (0.019) &
0.343 (0.254) &
0.762 (0.210) &
0.553 (0.029) \\

3 & 3 & 2 &
0.835 (0.011) &
0.752 (0.015) &
0.670 (0.088) &
0.819 (0.081) &
0.745 (0.015) \\

3 & 5 & 2 &
0.834 (0.013) &
0.748 (0.018) &
0.649 (0.103) &
0.830 (0.088) &
0.739 (0.020) \\

\bottomrule
\end{tabular}
}
\end{table}

When the signal strength was weak (\(\alpha_1=0.5\)), all fitted models demonstrated relatively poor discrimination performance. However, as the number of latent dimensions increases,
the AUC values improved to  0.590 (\(D_{\text{fit}}=3\)) and 0.585 (\(D_{\text{fit}}=5\)), respectively. In this setting, sensitivity was particularly low across all models, indicating difficulty detecting ASD subjects under weak separation between groups. Nevertheless, specificity remained relatively high, ranging from 0.834 with \(D_{\text{fit}}=3\) to 0.851  with \(D_{\text{fit}}=5\), suggesting that the models were more effective at identifying NT subjects than ASD subjects.

As the signal strength increased to \(\alpha_1=1\), classification performance improved substantially for models fitted with \(D_{\text{fit}}=3\) and \(D_{\text{fit}}=5\). The correctly specified model (\(D_{\text{fit}}=3\)) achieved an AUC of 0.706 with a balanced accuracy of 0.623, while the over-specified model (\(D_{\text{fit}}=5\)) produced nearly identical performance with an AUC of 0.701 and balanced accuracy of 0.621. In contrast, the under-specified model (\(D_{\text{fit}}=1\)) showed considerably weaker discrimination ability, with an AUC of only 0.569 and substantially reduced sensitivity.

Under the strongest signal setting (\(\alpha_1=2\)), the proposed framework achieved strong classification performance when the latent dimension was correctly specified or moderately over-specified. The correctly specified model (\(D_{\text{fit}}=3\)) achieved the best overall performance, with an AUC of 0.835, accuracy of 0.752, sensitivity of 0.670, specificity of 0.819, and balanced accuracy of 0.745. The over-specified model (\(D_{\text{fit}}=5\)) yielded nearly identical results, with only minimal reductions in balanced accuracy and sensitivity. In contrast, fitting an under-specified model (\(D_{\text{fit}}=1\)) resulted in substantially lower performance across all metrics, including an AUC of 0.607 and balanced accuracy of 0.553.

Overall, these results demonstrate that the proposed modelling framework is relatively robust to moderate over-specification of the latent dimension. Models fitted with \(D_{\text{fit}}=5\) produced performance comparable to the correctly specified model across all signal settings. However, under-specification of the latent dimension resulted in noticeable degradation in classification accuracy and discrimination ability, indicating that insufficient latent dimensionality may fail to capture important sources of functional variability present in the data.

\section{Results for HRI Data}
\label{sec:results}

In this section, we apply the proposed Bayesian latent score model to the HRI dataset described in Section~\ref{sec:motivation}. We evaluate classification performance, beginning with the selection of the latent dimension $D$ using model fit and within-sample discrimination criteria calculated from a fixed training partition, followed by an assessment of out-of-sample performance through stratified five-fold cross-validation and comparisons with two-stage FPCA-based classifiers, described in Section~\ref{sec: Competitor classification methods}. The results based on a full training dataset are also included. Next, we provide model interpretation by examining estimated mean AU intensity trajectories for the ASD and NT groups, identifying latent traits associated with ASD status based on the posterior distributions of logistic regression coefficients, and ranking the contributions of emotion--AU combinations using the importance measure. Finally, we characterize ASD--NT differences in posterior predictive trajectories and assess predictive uncertainty through the empirical coverage of posterior predictive intervals for withheld participants.

\subsection{Classification}


To select the number of latent dimensions,  model selection was conducted on a single-fold by fixing the first cross-validation split and fitting models with $D\in\{3,5,8,10,12\}$ on the training data $\mathcal{D}^{(-1)}$.
For each model, 100
posterior draws were used to estimate posterior probabilities of ASD status for each individual in the training partition. In addition to the within-sample classification AUC, 
model fit was assessed using the evidence lower bound (ELBO), summarized as the mean of the final five optimization iterations.
As shown in Table~\ref{tab:D_selection}, the training ELBO increased monotonically as the latent dimension increased from $D = 3$ to  $D = 12$, indicating improved in-sample model fit. The highest ELBO was obtained for the largest candidate dimension $D=12$, suggesting that more complex latent representations provided a better explanation for the curves in the training data. The in-sample AUC also increased with $D$, from 0.792 for $D = 3$ to 0.889 for $D = 5$ and 0.931 for $D = 8$, but the gains diminished for larger dimensions, with AUC values of 0.958 for $D = 10$ and 0.963 for $D = 12$. Specificity remained stable across all models (0.93–0.96), whereas sensitivity increased from 0.50 for $D = 3$ to 0.75 for $D = 8$ and 0.88 for $D = 10$, before decreasing slightly to 0.81 for $D = 12$.

Although both the ELBO and the within-sample AUC continued to improve beyond $D = 8$, the improvement in discrimination was small relative to the gains at lower dimensions: AUC increased by 0.032 from $D = 8$ to $D = 12$, compared with 0.139 from $D = 3$ to $D = 8$. This suggests that additional latent dimensions primarily improved the fit to the $JK=68$ AU curves without enhancing the discrimination between the two classes.  Therefore, $D=8$ was selected as a parsimonious choice of the final latent dimension for the subsequent analysis. 
To assess the robustness of the selected latent dimension, models with $D=5$ and $D=10$ were also fitted during the full cross-validation procedure. This allows investigation of the performance when using somewhat less and somewhat more complex latent structures than the ones selected by our strategy. 

\begin{table}[t]
\centering
\scriptsize
\caption{Classification performance of Bayesian latent-trait models
and competing classifiers. Training metrics are reported as point
estimates, while CV classification metrics are reported as mean
(SD) across five folds. For both training and CV-test data, predicted ASD probabilities
are summarized as mean (SD) across participants within each
diagnostic group, after averaging each participant's predicted
probabilities over posterior draws. }
\label{tab:classification_comparison_full}

\begin{adjustbox}{max width=1\textwidth}
\begin{tabular}{llccccccc}
\toprule
Data & Dimension/Model &
AUC &
Accuracy &
Sensitivity &
Specificity &
Balanced Accuracy &
Mean ASD Prob. (NT) &
Mean ASD Prob. (ASD) \\
\midrule


Training & D=5 &
0.915 &
0.873 &
0.762 &
0.941 &
0.852 &
0.206 (0.201) &
0.665 (0.256) \\

Training & D=8 &
0.969 &
0.909 &
0.857 &
0.941 &
0.899 &
0.170 (0.184) &
0.730 (0.209) \\

Training & D=10 &
0.962 &
0.873 &
 	
0.809&
	
0.912 &
 	
0.861&
0.182 (0.189) &
 0.714 (0.205)
 \\

\midrule


CV-test & D=5 &
0.711 (0.201) &
0.723 (0.115) &
0.410 (0.349) &
0.905 (0.147) &
0.657 (0.157) &
0.219 (0.205) &
0.451 (0.267) \\

CV-test & D=8 &
0.861 (0.088) &
0.760 (0.109) &
0.510 (0.317) &
0.905 (0.147) &
0.707 (0.144) &
0.230 (0.213) &
0.529 (0.245) \\

CV-test & D=10 &
0.855 (0.050) &
0.743 (0.083) &
0.470 (0.282) &
0.905 (0.147) &
 0.687 (0.114)&
0.219 (0.215) &
0.495 (0.242)
 \\

\midrule

CV-FPCA & LASSO &
0.471 (0.047) &
0.564 (0.069) &
0.050 (0.112) &
0.886 (0.156) &
0.468 (0.062) &
0.373 (0.101) &
0.357 (0.089) \\

CV-FPCA & Elastic Net &
0.443 (0.078) &
0.618 (0.025) &
0.000 (0.000) &
1.000 (0.000) &
0.500 (0.000) &
0.385 (0.017) &
0.380 (0.013) \\

CV-FPCA & Ridge &
0.818 (0.135) &
0.637 (0.056) &
0.090 (0.124) &
0.971 (0.064) &
0.531 (0.054) &
0.299 (0.079) &
0.414 (0.105) \\

CV-FPCA & SVM &
0.605 (0.328) &
0.638 (0.184) &
0.250 (0.354) &
0.886 (0.120) &
0.568 (0.209) &
0.388 (0.124) &
0.419 (0.123) \\

\bottomrule
\end{tabular}
\end{adjustbox}
\end{table}

Table~\ref{tab:classification_comparison_full} summarizes the classification
performance of the proposed Bayesian latent-trait models and competing
machine-learning classifiers. For the training data that included all 17 AUs across 4 emotions for all 55 subjects, in-sample classification performance again peaked at the selected $D=8$, when averaged over all five CV splits. The training classification performance improved from $D=5$ (AUC = 0.915, balanced accuracy = 0.852) to $D=8$, where the highest AUC (0.969) and balanced accuracy (0.899) were achieved. A further increase to $D=10$ resulted in a slight reduction in performance (AUC = 0.962, balanced accuracy = 0.861).

In cross-validation, the \(D=8\) model also showed the strongest out-of-sample
performance among the proposed Bayesian models, with a mean AUC of 0.861 and balanced
accuracy of 0.707. 
Consistent with the simulation results from Section \ref{sec:dim_miss}, the  $D=5$ smaller model had meaningfully worse predictions at an AUC of 0.711; the model with additional, possibly unnecessary, latent dimensions, had competitive but slightly degraded predictions (AUC = 0.855).
Although the AUC of the
\(D=8\) model indicates strong discrimination, sensitivity remained moderate
(\(0.510\)), whereas specificity (\( 0.905\)) remained high. This suggests that the classifier was more
effective at identifying NT subjects than ASD subjects.
The posterior probabilities of ASD group membership for each individual as estimated by \eqref{eq:pi logit} show effective separation between the classes in both the training and out-of-sample results.


The results for the competing standard two-stage FPCA methods \citep{ramsay2005principal,wang2024review} show that all competing methods yielded substantially worse prediction than our Bayesian latent trait factor model.
 Ridge regression on the estimated FPCA scores performed best of these, with a relatively high AUC
(\(0.818\)), but exhibited very low sensitivity (\(0.090\)), indicating poor
ability to identify ASD subjects despite acceptable ranking performance.
LASSO and Elastic Net performed poorly overall, with AUC values below 0.5 and
minimal or zero sensitivity. SVM demonstrated moderate discrimination ability overall
with high variability in its performance. 
The probability summaries further highlight poor group
separation relative to the proposed Bayesian model, as the mean ASD probabilities for the true ASD participants and the NT controls are approximately the same.


Our results suggest that the proposed Bayesian latent-trait
framework provides improved discrimination performance, stronger probabilistic
risk separation, and more balanced sensitivity-specificity trade-offs compared
with standard FPCA-based machine-learning classifiers.

\subsection{Interpretation of Action Units Intensity Differences by ASD Status}

\begin{figure}[t]
\centering
\includegraphics[width=0.8\textwidth]{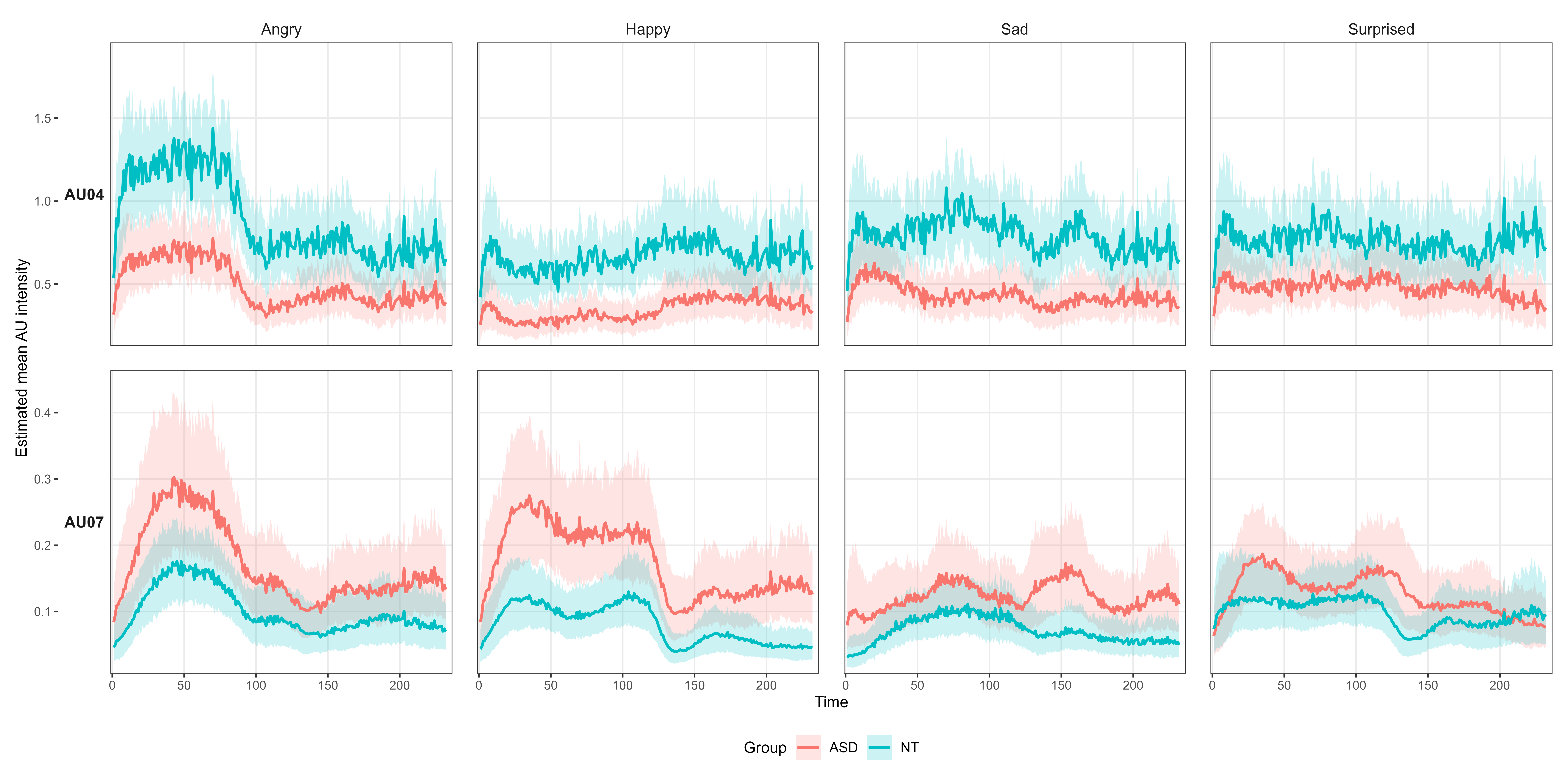}
\caption{Estimated mean intensities and 95\% credible intervals for AUs 04 (Brow Lowerer) and 07 (Lid Tightener) in neurotypical  children and children diagnosed with ASD.}
\label{fig:mean_trajectories}
\end{figure}

 In addition to the classification performance of our model, we consider inference related to the functional curves. 
Figure~\ref{fig:mean_trajectories} presents the estimated mean curves with 95\% credible intervals for two AUs and all four emotions, comparing NT  children and children diagnosed with ASD. These come from the  posterior predictive draws based on a full data refit with the previously selected $D=8$ dimension. Similar figures across other AU-emotions combinations can be used for direct interpretation of the results. 

The well-pronounced differences in the majority of regions in AU04 (Angry, Happy and Sad) and AU07 (Happy) curves are immediately apparent, with their credible intervals showing only small overlaps. AU04 involves the contraction of the corrugator supercilii, depressor supercilii, and procerus muscles of the brow, and  often signals  expressive modulation, emotion regulation, or engagement. AU07 is driven mainly by the orbicularis oculi muscle, resulting in tightening of the upper and lower eyelids and a narrowing of the palpebral fissure. This action is commonly associated with increased emotional intensity, effort, or tension \citep{RN94, trevisan2018facial,ji2025hugging}. It is well recognized that NT children may demonstrate richer modulation of facial expressivity, while  children diagnosed with ASD show flatter or less coordinated AU activation patterns, leading to lower mean intensities even when the emotion is correctly identified internally \citep{trevisan2018facial, weiss2019less}. These findings are consistent with prior reports of reduced or atypical facial expressivity in ASD and suggest that AU04 may be one contributor to those broader differences \citep{grossard2018children, witherow2024pilot}. 
The increased AU07 activation observed in ASD participants may reflect differences in visual attention, facial motor coordination, expression intensity, or compensatory engagement during the imitation task. Because AU07 can be influenced by multiple cognitive and affective processes, the specific mechanism underlying this finding cannot be determined from the present data.

The posterior summaries of the logistic regression coefficients provided in Table~\ref{tab:alpha_summary} indicate that only a subset of the latent traits  $\{3,6,7,8\}$ contributed substantially to ASD classification. For our selected model, $\alpha_3$ exhibited the strongest association with ASD status ($\hat{\alpha}_3$=2.15, 95\% CI: [1.24, 3.04]), whereas $\alpha_6$
($\hat{\alpha}_6$ = -1.21, 95\% CI: [-1.97, -0.44]), $\alpha_7$
($\hat{\alpha}_7$  = 1.17, 95\% CI: [0.07, 2.21]),  and $\alpha_8$ ($\hat{\alpha}_8$ = -1.36, 95\% CI: [-2.24, -0.42]) showed moderate associations. The remaining latent dimensions had posterior credible intervals containing zero, suggesting limited independent contribution to the classification model.

For the four latent dimensions that were significantly associated with ASD, we consider the trait importance measure $\hat{S}_{jkd}$ from (\ref{eq:B_importance}). Table~\ref{tab:B_importance} provides the top five highest-ranking $\hat{S}_{jkd}$ emotion--AU combinations for each $d=3,6,7,8$. Latent dimension 3 was dominated by AU07 (Lid Tightener), which consistently ranked highest across multiple emotions. The largest importance was observed for Angry--AU07 ($\hat{S}_{Ang,AU07} 
= 49.92$, 95\% CI: [36.69, 65.15]), followed by Happy--AU07 ($\hat{S}_{Hap,AU07}=48.50$, 95\% CI: [34.76, 63.41]) and Sad--AU07 ($\hat{S}_{Sad,AU07}=38.01$, 95\% CI: [25.03, 53.12]). Angry--AU06 and Surprised--AU07 also ranked among the five most influential combinations, indicating that this latent trait is primarily characterized by activity involving AU07 across several emotional expressions.

Latent dimension 6 was characterized predominantly by activity in AU14 (Dimpler). Angry--AU14 exhibited the largest importance ($\hat{S}_{Ang,AU14}=38.28$, 95\% CI: [28.29, 48.76]), followed by Sad--AU14 ($\hat{S}_{Sad,AU14}=32.81$, 95\% CI: [23.26, 43.48]) and Happy--AU14 ($\hat{S}_{Hap,AU14}=30.26$, 95\% CI: [21.01, 40.52]). Additional highly ranked combinations included Angry--AU10 and Happy--AU12, suggesting that this latent trait captures coordinated variation among lower-face action units.

Compared with dimensions 3 and 6, latent dimension 7 displayed smaller importance values and a more heterogeneous pattern. The largest contribution arose from Sad--AU01 ($\hat{S}_{Sad,AU01}$=16.04, 95\% CI: [8.32, 25.87]), followed by Happy--AU25 ($\hat{S}_{Hap,AU25}=15.59$, 95\% CI: [6.96, 26.59]), Happy--AU06 ($\hat{S}_{Hap,AU06}=15.35$, 95\% CI: [7.52, 25.05]), Angry--AU01 ($\hat{S}_{Ang,AU01}$=15.05, 95\% CI: [6.80, 25.88]), and Sad--AU14 ($\hat{S}_{Sad,AU14}=14.92$, 95\% CI: [6.58, 25.31]). These results indicate that the information represented by this latent dimension is distributed across multiple action units and emotions rather than being concentrated in a single facial movement.

Latent dimension 8 was dominated by AU14 across several emotions, similarly to latent dimension 6. The largest importance was observed for Surprised--AU14 ($\hat{S}_{Sur,AU14}=34.07$, 95\% CI: [22.05, 48.42]), followed by Angry--AU14 ($\hat{S}_{Ang,AU14}=27.24$, 95\% CI: [16.01, 41.11]) and Sad--AU14 
($\hat{S}_{Sad,AU14}=24.58$, 95\% CI: [14.87, 36.39]). Additional influential combinations included Sad--AU04 and Sad--AU17. Together, these findings suggest that latent dimension 8 primarily captures variation in lower-face activity associated with AU14 while also incorporating contributions from brow lowering and chin raising during sad facial expressions. Thus, our model distinguishes facial expression patterns through combinations of latent features rather than through individual action units alone.

Overall, the latent trait analysis demonstrated that only a relatively small subset of emotion--AU combinations accounted for most of the variation associated with the ASD-discriminative latent dimensions. In particular, AU07 and AU14 repeatedly emerged among the highest-ranked combinations across multiple emotions. These facial action units therefore appear to play a particularly important role in characterizing latent features used by the proposed classifier. Although AU14 emerged as an important contributor to several ASD-discriminative latent dimensions, the existing ASD literature  provides relatively limited evidence regarding the specific role of this action unit. In contrast,  the other most relevant muscle group AU07 has been examined in previous studies of facial
emotion expression in ASD population \citep{trevisan2018facial, weiss2019less, witherow2024pilot}. Therefore, its repeated appearance may reflect broader alterations in lower-face expressive coordination rather than an AU14-specific ASD marker.


Figure \ref{fig:posterior_group_heatmap} presents the posterior predictive time-averaged differences $\bar{\Delta}_{jk}^{(s)}$ in AU intensity between ASD and neurotypical participants across all emotion–AU combinations as computed by equation \eqref{eq:time_averaged_difference}. 
Most posterior mean differences were close to zero, indicating similar predicted facial dynamics for many action units. The largest and most consistent group difference was observed for AU04 (Brow Lowerer), for which neurotypical participants exhibited higher predicted activation than participants with ASD across all four emotions (posterior mean differences ranging from -0.21 to -0.32). In contrast, AU07 (Lid Tightener) showed higher predicted activation in ASD participants, with the strongest evidence occurring during the Happy expression (posterior mean difference = 0.17, $95\%$ CI: [0.029, 0.328]). Smaller differences were observed for AU10 and AU12, whereas the remaining action units exhibited minimal posterior evidence of systematic group differences. Overall, the posterior predictive analysis suggests that only a limited subset of facial action units contributes substantially to the separation between ASD and neurotypical participants, consistent with the latent trait interpretation.

We further validate our estimated AU intensity curves by comparing the posterior predictive quantities for withheld individuals to assess agreement. 
For each individual, we generate 50\%, 80\%, and 95\%  posterior predictive intervals for each emotion--AU curve corresponding to their ASD status using the posterior samples from the fold excluding $i$ from the training data. We then assess pointwise coverage 
based on whether $Y_{ijk}(t)$ is contained in the posterior interval, averaged across all individuals within a group across test folds.

\begin{table}[t]
\centering
\caption{Posterior predictive interval coverage by diagnostic
group across emotion--AU combinations.}
\label{tab:overall_group_coverage_D8}
\small
\setlength{\tabcolsep}{5pt}
\renewcommand{\arraystretch}{1.1}

\begin{tabular}{lccc}
\toprule
\textbf{Group} &
\textbf{50\% PI} &
\textbf{80\% PI} &
\textbf{95\% PI} \\
\midrule
ASD & 35.9 (14.3) & 76.5 (10.5) & 95.3 (2.7) \\
NT  & 41.5 (15.8) & 80.5 (9.7) & 96.0 (2.8) \\
\bottomrule
\end{tabular}

\vspace{2mm}

\begin{minipage}{1\linewidth}
\footnotesize
\textit{Note.} Values are presented as mean coverage
percentage (SD) across 68 emotion--AU combinations.
SD reflects variability across emotion--AU
combinations rather than across subjects.
PI = posterior predictive interval;
ASD = autism spectrum disorder;
NT = neurotypical.
\end{minipage}

\end{table}

Table~\ref{tab:overall_group_coverage_D8} summarizes these empirical coverage rates. For neurotypical participants, the observed coverage rates were 41.5\%, 80.5\%, and 96.0\% and for autistic participants, they were 35.9\%, 76.5\%, and 95.3\%, respectively. Coverage for the 95\% interval closely matches the nominal level, indicating that the proposed model is well calibrated for previously unseen participants. In contrast, the 50\% and 80\% intervals showed some undercoverage, particularly in the ASD group, suggesting that the model tended to underestimate variability in the central portion of the predictive distribution.
In addition, the ASD group consistently demonstrated lower empirical coverage than the neurotypical group across those three interval levels. 
The reduced coverage observed for ASD participants is consistent with the greater variability of facial expression dynamics within this group \citep{trevisan2018facial}, although model misspecification cannot be ruled out.
We also report the 95\% coverage rates for each emotion–AU curve in Table \ref{tab:AU_emotion_coverage_95} of the supplementary materials. With a few exceptions, the coverage is close to the nominal rate across all of the 136 curves (68 per class).



\section{Discussion}
\label{sec:discussion}

The proposed modeling framework offers several important advantages for the classification of multivariate functional data. 
The hierarchical decomposition of latent scores into mean and global subject-level traits $\boldsymbol{\theta}_i$ 
allows the model to isolate stable subject-level effects from the population mean effects. It reduces confounding and prevents the global latent trait from being absorbed into the population mean. Our model structure is closely related to  Bayesian functional mixed-effects models \citep{fruhwirth2025sparse,nolan2025efficient}, as well as latent factor approaches for high-dimensional functional data in which covariates and outcomes are linked through shared latent variables or random effects \citep{montagna2012bayesian,samsul2025dynamic,tavakoli2025factor}. 


The joint integration of the functional model with a logistic regression layer provides a principled probabilistic link between the learned latent traits and ASD classification. Because the classifier depends only on the global latent trait $\boldsymbol{\theta}_i$, the resulting predictions are based on stable subject characteristics. This type of supervised latent representation is related to recent covariate-dependent Bayesian latent modeling frameworks, where embedding a regression layer directly into the latent space improves identifiability, interpretability, and outcome-oriented representation learning \citep{li2023integrating,zhou2025bayesian, mauri2025factor}. Consequently, our proposed approach may yield a more robust and interpretable classifier that is less sensitive to transient fluctuations and more likely to generalize to new subjects.

To address scale non-identifiability in the latent trait components, we replaced the covariance parameterization of subject-level random effects with a correlation-only expression. Specifically, latent traits were assigned unit marginal variances and a fixed correlation structure, such that $\boldsymbol{\theta}_i \sim \mathcal{MVN}_D(\mathbf{0}, \mathbf{I}_{\theta})$, where $\mathbf{I}_{\theta}$ 
is an identity matrix. 
This parameterization removes arbitrary scale trade-offs between the latent traits, 
the regression matrices $\mathbf{B}_{jk}$ 
 in the functional model, and the logistic regression coefficients $\boldsymbol{\alpha}$. As a result, the model avoids confounding between scale parameters across hierarchical levels, leading to improved variational inference stability \citep{Gelman2013bayesian,betancourt2017conceptual}. Moreover, because the latent variables are standardized, the logistic regression coefficients $\boldsymbol{\alpha}$ can be interpreted as effects per unit (approximately one standard deviation) change in the latent traits, providing a more meaningful and comparable interpretation across model components. Finally, since the decomposition $\mathbf{F}_\star \tilde{\boldsymbol{\lambda}}_{ijk}$ is not unique (it can rotate and rescale), the introduction of the soft constraint  $\mathbf{F}_\star^\top \mathbf{F}_\star \approx \mathbf{I}$ reduces this ambiguity by encouraging the loading functions to be nearly orthogonal and similarly scaled. As  demonstrated in previous work, a strict enforcement of mutual orthogonality on the factor loadings is possible through appropriate priors \citep{jauch2021monte, sartini2025fast} but, at the same time, it is computationally
challenging \citep{byrne2013geodesic, duan2020bayesian}. Our method provides an additional way of addressing this problem alongside other soft orthogonality techniques with applications to functional data analysis \citep{matuk2022bayesian,sugasawa2025sequential}.

The simulation studies demonstrate that the proposed Bayesian latent-trait
framework provides consistently improved classification performance relative to
the standard FPCA + Logistic classifier \citep{koner2023second, wang2024review} across a wide range of latent
dimensions and signal strengths. In particular, the Bayesian model achieved
higher AUC and balanced accuracy values in most scenarios, with the largest
improvements observed under moderate and strong signal settings. These gains
were primarily driven by improved sensitivity, suggesting that directly modeling
subject-level latent structure within our framework more
effectively captures ASD-related heterogeneity in multivariate functional facial
expression trajectories.  The results further indicate that classification
performance improves as latent group separation increases, while fitting the data with too few latent dimensions $D$ may fail to adequately represent the
underlying functional variability. 
Although higher-dimensional models generally
improved discrimination performance, 
there is some degradation of classification performance when the model is overfit with too many latent features.

Our analysis of the motivating HRI dataset suggests that the strongest discrimination performance was observed for the \(D=8\) model among the latent dimensions considered. This finding should be interpreted in the context of the multivariate structure of the data, which comprises 17 facial AUs measured across 4 emotions, resulting in 68 functional trajectories per participant. In this setting, eight latent dimensions provide a relatively compact representation of potentially complex patterns of variation across facial expressions. 
The strong discrimination observed for $D=8$ suggests that allowing moderate flexibility in the shared latent representation may help capture variation relevant to distinguishing ASD and NT participants 
without oversimplifying the
underlying functional structure \citep{bartholomew2011latent}. Such variation may involve differences in expression intensity, temporal dynamics, or coordination across action units and emotions between ASD and NT participants \citep{trevisan2018facial, li2019facial}. Importantly, the observed improvement in discrimination does not imply that eight dimensions represent the intrinsic dimensionality of the underlying functional process. It provided a useful empirical representation for the present HRI dataset among the dimensions evaluated. Recall that we intentionally selected $D=8$ based on the stability in the within sample predictions.  Further increasing $D$ improved the overall model fit as measured by the ELBO, suggesting better explanatory performance for the 68 curves.

Several limitations of the proposed framework should be acknowledged. First, parameter estimation was performed using a mean-field Variational Bayes (VB) approximation rather than full Markov chain Monte Carlo (MCMC) inference due to the substantial computational cost of fitting high-dimensional hierarchical functional models. Although VB provides scalable and computationally efficient inference, it is well known that variational approximations may underestimate posterior uncertainty and may not fully capture multimodal posterior dependence structures \citep{blei2017variational, kruschke2013bayesian}. This approximation may partially explain the undercoverage of the 50\% and 80\% predictive intervals. Second, the latent dimensionality \(D\) was selected based on somewhat ad hoc criteria rather than estimated adaptively from the data. While sensitivity analyses suggested relatively stable classification performance for increases in $D$, inappropriate choices of \(D\) will affect model flexibility. In addition, the observed imbalance between sensitivity and specificity may partially
reflect the unequal sample sizes between ASD and NT subjects. Since class imbalance is particularly challenging in medical and diagnostic
classification problems, where minority-class observations are often more
difficult to detect and classifiers may favor only the dominant class \citep{sun2009classification,salmi2024handling}, further research is needed in that area. Finally, the proposed classifier is based primarily on stable subject-level latent traits and does not directly incorporate emotion-specific or transient state effects into the classification layer. The inclusion of emotion-dependent variability may contain clinically relevant information on NT vs. ASD differences in facial emotion imitation experiments \citep{trevisan2018facial,alam2025robust,ji2025hugging}. Future work can investigate joint models that combine global latent traits with emotion-specific latent representations, or state effects, to better capture dynamic behavioral responses across emotional conditions within NT and ASD groups to improve the classification performance.


\section*{Declaration of conflicting interests}
The authors declare no potential conflicts of interest with respect to the research, authorship and/or
publication of this article.



\section*{Funding}
The study was funded by the National Science Foundation grant SCH: INT: Adaptive Partnership for the
Robotic Treatment of Autism (Award No. 1838808). The authors declare they have no financial interests.

\section*{Supplementary materials}
Supplemental materials are available for this article online. The R code implementing the proposed Bayesian multivariate functional modeling framework, model fitting, coverage and evaluation procedures is available in
the GitHub repository: \href{https://github.com/ivk4399/Bayesian-Multivariate-Functional-Model}
{\texttt{Bayesian-Multivariate-Functional-Model}}.

\bibliography{Reference}



\newpage
\section*{Supplementary materials}

\renewcommand{\thefigure}{S\arabic{figure}}
\setcounter{figure}{0}
\renewcommand{\thetable}{S\arabic{table}}
\setcounter{table}{0}




\textbf{Milo robot image}:

\begin{figure}[!ht]
\centering
\includegraphics[width=0.9\textwidth]{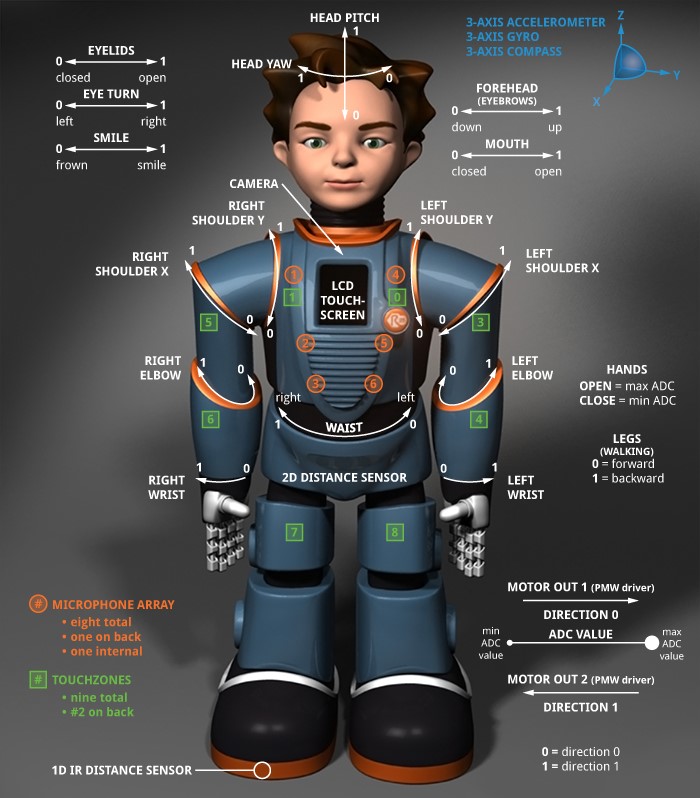}
\caption{Milo Robot (Acapela Group, 2025)}
\label{fig:Milo}
\end{figure}

\medskip

\newpage

\begin{table}[!ht]
\centering
\caption{Facial muscles corresponding to selected facial Action Units (AUs).}
\label{tab:AU_muscles}
\begin{tabular}{cll}
\hline
\textbf{AU} & \textbf{Action Unit Name} & \textbf{Primary Muscle(s)} \\
\hline
1  & Inner Brow Raiser        & Frontalis (pars medialis) \\
2  & Outer Brow Raiser        & Frontalis (pars lateralis) \\
4  & Brow Lowerer             & Corrugator supercilii, Depressor supercilii, Procerus \\
5  & Upper Lid Raiser         & Levator palpebrae superioris \\
6  & Cheek Raiser             & Orbicularis oculi (pars orbitalis) \\
7  & Lid Tightener            & Orbicularis oculi (pars palpebralis) \\
9  & Nose Wrinkler            & Levator labii superioris alaeque nasi \\
10 & Upper Lip Raiser         & Levator labii superioris, Caput infraorbitalis \\
12 & Lip Corner Puller        & Zygomaticus major \\
14 & Dimpler                  & Buccinator \\
15 & Lip Corner Depressor     & Depressor anguli oris (Triangularis) \\
17 & Chin Raiser              & Mentalis \\
20 & Lip Stretcher            & Risorius \\
23 & Lip Tightener            & Orbicularis oris \\
25 & Lips Part                & Depressor labii, Relaxation of orbicularis oris \\
26 & Jaw Drop                 & Masseter, Temporalis, Pterygoids (jaw relaxation) \\
45 & Blink                    & Orbicularis oculi \\
\hline
\end{tabular}
\end{table}

\vspace{7cm}

\textbf{AU04 (Brow Lowerer) Intensity Across Emotions}

\begin{figure}[H]
\centering
\includegraphics[width=0.5\textwidth]{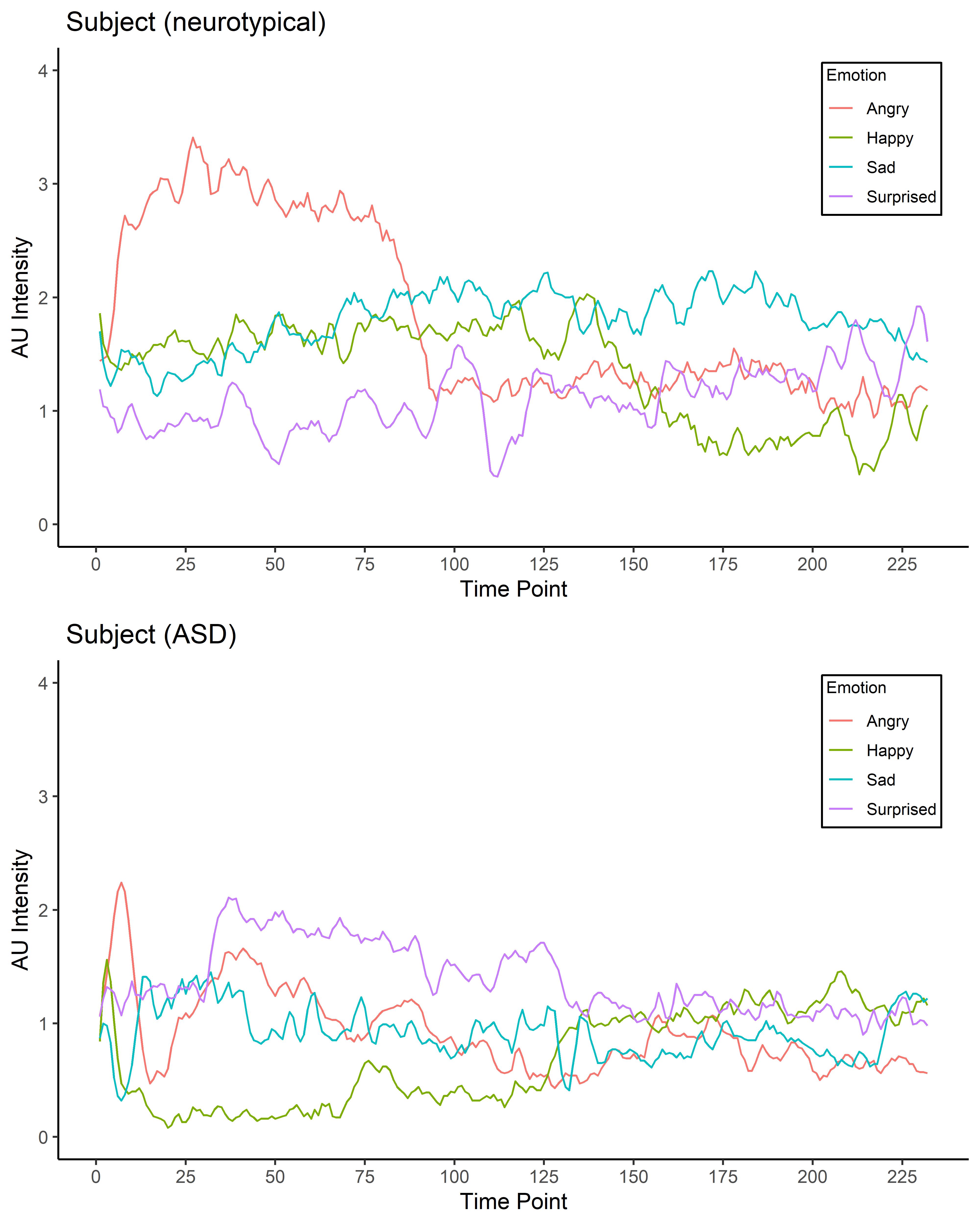}
\caption{AU04 intensity data measured at 232 time points by OpenFace software for two subjects (top: neurotypical, bottom: diagnosed with ASD). Different emotions for the same subject are indicated by color and overlaid.}
\label{fig:AU04 Intensities}
\end{figure}

\newpage

\textbf{Single-fold model selection results}


\begin{table}[H]
\centering
\caption{Model selection results across
candidate dimensions. The ELBO is summarized by the mean of the final five optimization iterations. Predictive performance was evaluated on the same training fold using a fixed classification threshold of 0.5.}
\label{tab:D_selection}
\begin{tabular}{ccccccc}
\toprule
\textbf{$D$} &
\textbf{ELBO} &
\textbf{AUC} &
\textbf{Accuracy} &
\textbf{Sensitivity} &
\textbf{Specificity} &
\textbf{Balanced Accuracy} \\
\midrule
3  & $-982{,}282.1$ & 0.792 & 0.77 & 0.50 & 0.93 & 0.71 \\
5  & $-928{,}743.8$ & 0.889 & 0.79 & 0.56 & 0.93 & 0.74 \\
8  & $-858{,}346.8$ & 0.931 & 0.86 & 0.75 & 0.93 & 0.84 \\
10 & $-852{,}087.1$ & 0.958 & 0.91 & 0.88 & 0.93 & 0.90 \\
12 & $-815{,}359.4$ & 0.963 & 0.91 & 0.81 & 0.96 & 0.89 \\
\bottomrule
\end{tabular}
\end{table}

\newpage

\textbf{Posterior Summaries}

\begin{table}[H]
\centering
\caption{Posterior summaries of the logistic regression coefficients for the selected model ($D=8$). Posterior means and 95\% credible intervals are reported. Coefficients whose 95\% credible intervals exclude zero are shown in bold.}
\label{tab:alpha_summary}
\begin{tabular}{lcc}
\toprule
\textbf{Coefficient} & \textbf{Posterior Mean} & \textbf{95\% CI} \\
\midrule
$\alpha_0$ & $-0.385$ & $[-1.071,0.302]$ \\
$\alpha_1$ & $-0.359$ & $[-1.393,0.579]$ \\
$\alpha_2$ & $1.001$  & $[-0.412,2.497]$ \\
$\alpha_3$ & $2.149$ & $[1.239,3.037]$ \\
$\alpha_4$ & $1.168$  & $[-0.071,2.498]$ \\
$\alpha_5$ & $1.142$  & $[-0.209,2.405]$ \\
$\alpha_6$ & $-1.208$ & $[-1.974,-0.443]$ \\
$\alpha_7$ & $1.168$ & $[0.073,2.207]$ \\
$\alpha_8$ & $-1.363$ & $[-2.244,-0.420]$ \\
\bottomrule
\end{tabular}
\end{table}

\newpage

\textbf{Top five emotion--action unit (AU) combinations}

\begin{table}[H]
\centering
\caption{Top five emotion--action unit (AU) combinations contributing to the ASD-associated latent dimensions. Importance is defined as the posterior mean of $S_{jkd}=\sum_{r=1}^{D}B_{jk}[r,d]^2$, with corresponding 95\% credible intervals (CI).}
\label{tab:B_importance}
\scriptsize
\setlength{\tabcolsep}{5pt}
\renewcommand{\arraystretch}{1.15}

\begin{tabular}{ccclcc}
\toprule
\textbf{Latent Dimension} &
\textbf{Rank} &
\textbf{Emotion} &
\textbf{AU} &
\textbf{Importance} &
\textbf{95\% CI} \\
\midrule

\multirow{5}{*}{3}
&1&Angry      &AU07&49.9&[36.7,\;65.1]\\
&2&Happy      &AU07&48.5&[34.8,\;63.4]\\
&3&Sad        &AU07&38.0&[25.0,\;53.1]\\
&4&Angry      &AU06&25.1&[13.8,\;38.7]\\
&5&Surprised  &AU07&24.5&[14.3,\;35.8]\\
\midrule

\multirow{5}{*}{6}
&1&Angry      &AU14&38.3&[28.3,\;48.8]\\
&2&Sad        &AU14&32.8&[23.3,\;43.5]\\
&3&Happy      &AU14&30.3&[21.0,\;40.5]\\
&4&Angry      &AU10&29.8&[20.2,\;40.3]\\
&5&Happy      &AU12&29.4&[20.7,\;39.3]\\
\midrule

\multirow{5}{*}{7}
&1&Sad        &AU01&16.0&[8.3,\;25.9]\\
&2&Happy      &AU25&15.6&[7.0,\;26.6]\\
&3&Happy      &AU06&15.3&[7.5,\;25.1]\\
&4&Angry      &AU01&15.1&[6.8,\;25.9]\\
&5&Sad        &AU14&14.9&[6.6,\;25.3]\\
\midrule

\multirow{5}{*}{8}
&1&Surprised  &AU14&34.1&[22.0,\;48.4]\\
&2&Angry      &AU14&27.2&[16.0,\;41.1]\\
&3&Sad        &AU14&24.6&[14.9,\;36.4]\\
&4&Sad        &AU04&22.4&[12.9,\;33.3]\\
&5&Sad        &AU17&21.5&[12.0,\;32.3]\\

\bottomrule
\end{tabular}
\end{table}

\newpage
\textbf{Coverage rates by group for $D=8$ latent dimension}

\begin{table}[H]
\centering
\caption{Posterior predictive 95\% interval coverage by diagnostic group, facial action unit, and emotion.}
\label{tab:AU_emotion_coverage_95}

\scriptsize
\setlength{\tabcolsep}{3.5pt}
\renewcommand{\arraystretch}{0.90}

\begin{tabular}{lcccccccc}
\toprule
\multirow{2}{*}{\textbf{AU}} &
\multicolumn{2}{c}{\textbf{Angry}} &
\multicolumn{2}{c}{\textbf{Happy}} &
\multicolumn{2}{c}{\textbf{Sad}} &
\multicolumn{2}{c}{\textbf{Surprised}} \\
\cmidrule(lr){2-3}
\cmidrule(lr){4-5}
\cmidrule(lr){6-7}
\cmidrule(lr){8-9}
& \textbf{ASD} & \textbf{NT}
& \textbf{ASD} & \textbf{NT}
& \textbf{ASD} & \textbf{NT}
& \textbf{ASD} & \textbf{NT} \\
\midrule

AU01 & 94.2 & 95.1 & 97.5 & 98.4 & 90.0 & 97.8 & 95.4 & 97.0 \\
AU02 & 95.0 & 97.6 & 97.0 & 98.3 & 94.7 & 97.1 & 96.4 & 97.6 \\
AU04 & 85.6 & 92.0 & 93.0 & 92.2 & 94.5 & 89.5 & 94.9 & 88.1 \\
AU05 & 97.3 & 98.5 & 97.3 & 98.8 & 97.0 & 98.3 & 97.4 & 98.9 \\
AU06 & 94.6 & 92.4 & 93.6 & 90.6 & 97.5 & 93.3 & 98.6 & 92.9 \\
AU07 & 92.6 & 97.2 & 96.1 & 93.2 & 97.7 & 92.2 & 98.2 & 94.1 \\
AU09 & 97.0 & 98.1 & 95.7 & 99.1 & 97.4 & 98.6 & 98.9 & 97.7 \\
AU10 & 92.7 & 95.6 & 92.1 & 88.1 & 93.0 & 92.9 & 98.3 & 96.1 \\
AU12 & 92.0 & 99.6 & 91.7 & 98.0 & 99.4 & 97.5 & 99.8 & 97.6 \\
AU14 & 93.8 & 93.6 & 88.4 & 92.1 & 94.0 & 91.9 & 98.3 & 96.3 \\
AU15 & 97.1 & 97.6 & 95.8 & 98.1 & 97.5 & 97.1 & 97.4 & 98.8 \\
AU17 & 94.6 & 97.3 & 93.4 & 96.0 & 88.6 & 96.5 & 93.1 & 96.5 \\
AU20 & 97.5 & 97.4 & 96.9 & 98.9 & 97.1 & 97.7 & 96.8 & 97.5 \\
AU23 & 97.0 & 97.8 & 97.1 & 99.5 & 94.7 & 96.6 & 96.5 & 99.1 \\
AU25 & 97.7 & 96.9 & 97.9 & 98.3 & 92.7 & 95.8 & 94.5 & 96.2 \\
AU26 & 96.6 & 97.6 & 96.1 & 96.6 & 91.9 & 94.1 & 94.5 & 94.9 \\
AU45 & 92.8 & 93.4 & 96.5 & 95.0 & 92.8 & 94.3 & 94.8 & 95.3 \\

\bottomrule
\end{tabular}

\vspace{4mm}

\begin{minipage}{0.95\textwidth}
\scriptsize
\textit{Note.} Values represent pooled 95\% posterior
predictive interval coverage percentages for each
emotion--AU combination, calculated separately for
the autism spectrum disorder (ASD) and neurotypical
(NT) groups. Coverage was calculated as the proportion
of all available held-out prediction events,
$Y_{ijkt}$, falling within the corresponding
95\% posterior predictive intervals across five-fold
cross-validation. Coverage was pooled across subjects
and time points within each emotion--AU combination.
\end{minipage}

\end{table}

\newpage

\begin{figure}[H]
\centering
\includegraphics[width=1\textwidth]{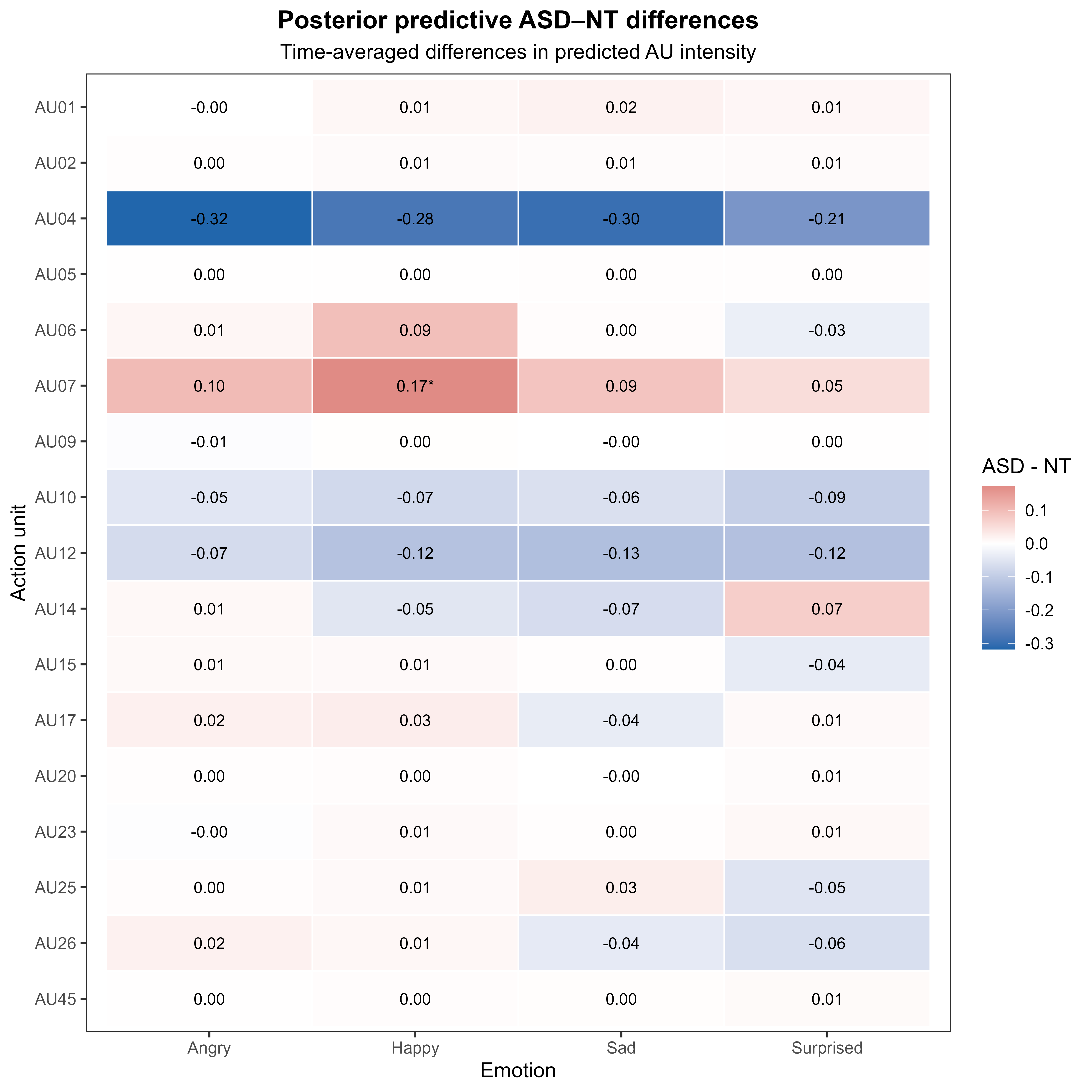}
\caption{Posterior predictive time-averaged differences in Action Unit (AU) intensity between the ASD and neurotypical (NT) groups across the four facial expressions. Cell values represent the posterior mean of the time-averaged difference (ASD$-$NT) for each emotion--AU combination. Positive values (red) indicate higher predicted AU intensity in the ASD group, whereas negative values (blue) indicate higher predicted intensity in the neurotypical group. An asterisk ($^*$) denotes combinations for which the 95\% posterior credible interval excludes zero. }
\label{fig:posterior_group_heatmap}
\end{figure}


\end{document}